\documentclass[amsmath,trackchanges, twocolumn]{aastex702}

\usepackage{rotating}
\usepackage{natbib}
\usepackage{makecell}
\usepackage{amsmath}
\usepackage{subfigure}
\usepackage{tabularx}
\setcitestyle{sort,comma}
\usepackage{afterpage}
\usepackage{subcaption}
\usepackage{csvsimple}

\usepackage{booktabs} 

\usepackage[none]{hyphenat}

\graphicspath{{./}{figures/}}

\begin{document}

\shorttitle{Rejuvenation of WASP-107\,b}

\title{\large{Tidal Rejuvenation: Recent High-Eccentricity Migration \\ as the Origin of WASP-107 b’s Inflated Radius Today}}


\author[0009-0005-9152-9480]{Christopher Monaghan} 
\affiliation{Department of Earth, Planetary, and Space Sciences, University of California, Los Angeles, Los Angeles, CA, USA}
\affiliation{Department of Physics and Trottier Institute for Research on Exoplanets, Universit\'{e} de Montr\'{e}al, Montreal, QC, Canada}
\email[show]{christopherm@ucla.edu}

\author[0000-0001-7961-3907]{Samuel W. Yee}
\affiliation{Department of Earth, Planetary, and Space Sciences, University of California, Los Angeles, Los Angeles, CA, USA}
\email{template1@uni.com}

\author[0000-0001-5578-1498]{Bj\"{o}rn Benneke}
\affiliation{Department of Earth, Planetary, and Space Sciences, University of California, Los Angeles, Los Angeles, CA, USA}
\affiliation{Department of Physics and Trottier Institute for Research on Exoplanets, Universit\'{e} de Montr\'{e}al, Montreal, QC, Canada}
\email{template2@uni.com}

\author[0000-0002-2875-917X]{Caroline Piaulet-Ghorayeb}
\altaffiliation{E. Margaret Burbidge Postdoctoral Fellow}
\affiliation{Department of Astronomy \& Astrophysics, University of Chicago, 5640 South Ellis Avenue, Chicago, IL 60637, USA}
\email{template3@uni.com}

\author[0000-0001-6809-3520]{Pierre-Alexis Roy} 
\affiliation{Department of Earth, Planetary, and Space Sciences, University of California, Los Angeles, Los Angeles, CA, USA}
\affiliation{Department of Physics and Trottier Institute for Research on Exoplanets, Universit\'{e} de Montr\'{e}al, Montreal, QC, Canada}
\email{template4@uni.com}

\author[0000-0001-6635-5080]{Ankan Sur}
\affiliation{Department of Earth, Planetary, and Space Sciences, University of California, Los Angeles, Los Angeles, CA, USA}
\email{template5@uni.com}

\author[0000-0002-0298-8089]{Hilke E. Schlichting}
\affiliation{Department of Earth, Planetary, and Space Sciences, University of California, Los Angeles, Los Angeles, CA, USA}
\email{template6@uni.com}

\author[0000-0002-2195-735X]{Louis-Philippe Coulombe} 
\affiliation{Planétarium de Montréal, Espace pour la Vie, 4801 av. Pierre-de Coubertin, Montréal, QC, Canada}
\affiliation{Department of Physics and Trottier Institute for Research on Exoplanets, Universit\'{e} de Montr\'{e}al, Montreal, QC, Canada}
\email{template7@uni.com}

\author[0000-0002-1199-9759]{Romain Allart} 
\affiliation{Department of Physics and Trottier Institute for Research on Exoplanets, Universit\'{e} de Montr\'{e}al, Montreal, QC, Canada}
\affiliation{Univ. Grenoble Alpes, CNRS, IPAG, F-38000 Grenoble, France}
\email{templat2932327@uni.com}

\author[0000-0001-9291-5555]{Charles Cadieux}
\affiliation{Observatoire de Genève, Département d’Astronomie, Université de Genève, Chemin Pegasi 51, 1290 Versoix, Switzerland}
\affiliation{Department of Physics and Trottier Institute for Research on Exoplanets, Universit\'{e} de Montr\'{e}al, Montreal, QC, Canada}
\email{templeple@uni.com}

\author[0000-0001-5848-6750]{Nicholas J. Connors} 
\affiliation{Waterloo Centre for Astrophysics and Department of Physics and Astronomy, University of Waterloo, Waterloo, Ontario, Canada}
\affiliation{Department of Physics and Trottier Institute for Research on Exoplanets, Universit\'{e} de Montr\'{e}al, Montreal, QC, Canada}
\email{template8@uni.com}

\author[0000-0001-6129-5699]{Nicolas B.\ Cowan}
\affiliation{Department of Physics, McGill University, 3600 rue University, Montréal, QC, H3A 2T8, Canada}
\affiliation{Department of Earth \& Planetary Sciences, McGill University, 3450 rue University, Montréal, QC H3A 0E8, Canada}
\email{template9@uni.com}

\author[0000-0003-4987-6591]{Lisa Dang}
\affiliation{Waterloo Centre for Astrophysics and Department of Physics and Astronomy, University of Waterloo, Waterloo, Ontario, Canada}
\email{template10@uni.com}

\author[0000-0002-6780-4252]{David Lafrenière}
\affiliation{Department of Physics and Trottier Institute for Research on Exoplanets, Universit\'{e} de Montr\'{e}al, Montreal, QC, Canada}
\email{template12313213131@uni.com}

\author[0000-0002-8573-805X]{Stefan Pelletier}
\affiliation{Department of Physics and Trottier Institute for Research on Exoplanets, Universit\'{e} de Montr\'{e}al, Montreal, QC, Canada}
\email{template11010@uni.com} 

\author[0000-0002-3328-1203]{Michael Radica}
\altaffiliation{NSERC Postdoctoral Fellow}
\affiliation{Department of Astronomy \& Astrophysics, University of Chicago, 5640 South Ellis Avenue, Chicago, IL 60637, USA}
\email{radicamc@uchicago.edu} 

\author[0000-0001-9987-467X]{Jared E.J. Splinter}
\affiliation{Trottier Space Institute at McGill, 3550 rue University, Montr\'eal, QC H3A 2A7, Canada}
\affiliation{Department of Earth \& Planetary Sciences, McGill University, 3450 rue University, Montréal, QC H3A 0E8, Canada}
\email{template1942@uni.com}

\begin{abstract}

The diversity of planetary systems has been unveiled by the continued discovery of planets without analogues in the solar system. The physical properties and orbital dynamics of such worlds have challenged existing theories of planetary formation and evolution. One such planet is the ultra low-density gas giant WASP-107\,b, whose Jupiter-like radius would suggest a core mass of only $\sim2M_{\mathrm{\oplus}}$ surrounded by a hydrogen envelope mass fraction exceeding $90\%$ based on planet structure models for its inferred age of 3.4 Gyrs. Here, we investigate alternative explanations by observationally constraining the eccentricity of WASP-107\,b via JWST NIRSpec G395M secondary eclipse observation in combination with existing transit observations and MAROON-X radial velocity measurements. Our joint analysis constrains the orbital eccentricity of WASP-107\,b to $0.021^{+0.019}_{-0.006}$. While this shows that the orbit is robustly non-circular, the planet's low eccentricity strongly disfavors ongoing eccentric tidal heating as the main source behind the planet's observed internal flux and inflated radius. Instead, we propose that a short-lived period of strong tidal heating during a recent high-eccentricity migration has reset the evolutionary clock of WASP-107\,b, making the planet appear like a young puffy Neptune with high interior entropy that continues to cool today. We also put our orbital constraints in context to the observed atmospheric methane depletion on WASP-107\,b, but we suggest that even the intense tidal heating during the recent past cannot explain the reported methane depletion alone. Complex non-equilibrium atmospheric chemistry or other effects are likely to play a role in explaining the nature of WASP-107\,b's inflation.

\end{abstract}



\section{Introduction}\label{sec:intro}

One of the most surprising discoveries in the early realm of exoplanet science was the existence of Jovian worlds on extremely close orbits around their host stars \citep{1995Natur.378..355M, 1997ApJ...474L.115B, 2000ApJ...529L..45C, Henry_Marcy_Butler_Vogt_1999}. Since their initial discovery and classification, many hot Jupiters in particular have been observed to host radii far exceeding those expected from thermal evolution models, indicating that their inflation is caused by an interior heat source \citep{Bodenheimer_Lin_Mardling_2001, Guillot_Showman_2002, Baraffe_Chabrier_Barman_Allard_Hauschildt_2003, 2007ApJ...659.1661F}. Although the exact physics behind this discrepancy -- often referred to as the ``hot Jupiter radius anomaly" -- remain unknown, a clear trend of inflation is shown for gas giants with equilibrium temperatures in excess of 1000\,K \citep{2018AJ....155..214T, Thorngren_2025, Schmidt_Thorngren_Schlaufman_2026}. 

More recently, a number of much colder worlds have also been discovered with inflated radii, despite existing below the temperature threshold derived from hot Jupiters \citep[e.g.,][]{2011ApJ...726...52H, 2023AJ....166..181Y, 2024ApJS..272...32P, 2024NatAs...8..909B, Dransfield_Petit_Triaud_Guillot_Schmider_Abe_Agabi_Barkaoui_Baycroft_Bendjoya_etal._2026}. The presence of these colder, low-density gas giants challenges existing core-accretion models of planet formation. In particular, while the low densities of such planets may be explained by a particularly low core mass $M_{\mathrm{core}} \lesssim 5\,M_{\mathrm{\oplus}}$ and large gas envelope mass fraction \citep{2019ApJ...878...36L, Piaulet_Benneke_Rubenzahl_Howard_Lee_Thorngren_Angus_Peterson_Schlieder_Werner_etal._2021}, such cores would exist below the mass threshold required to initiate runaway gas accretion \citep{1996Icar..124...62P, 2008ASPC..398..235M}. By understanding the composition and orbital dynamics of these low-density gas giants, we may further probe the nature of their evolution.

One notable planet whose existence challenges contemporary theories of planet formation is WASP-107\,b, an inflated super-Neptune with a particularly low bulk density ($R_{\mathrm{p}} = 0.918\,R_{\mathrm{J}}$, $M_{\mathrm{p}} = 0.101\,M_{\mathrm{J}}$, $\rho_{\mathrm{p}} = 0.161\,$g/cm$^{3}$). Despite the near-Jovian radius of WASP-107\,b, radial velocity (RV) constraints have determined that the planet's mass is much lower than expected for an equivalently sized gas giant \citep{Anderson_Collier_Cameron_Delrez_Doyle_Gillon_Hellier_Jehin_Lendl_Maxted_Madhusudhan_etal._2017}. WASP-107\,b is a high-priority target for atmospheric characterization through transmission spectroscopy due to the planet's large scale height. Past transit observations of WASP-107\,b with the \textit{Hubble Space Telescope} (HST) revealed the presence of helium on an exoplanet for the first time, in addition to muted water vapor absorption and a notable lack of methane absorption \citep{Spake_Sing_Evans_Oklopcic_Bourrier_Kreidberg_Rackham_Irwin_Ehrenreich_Wyttenbach_etal._2018, Kreidberg_Line_Thorngren_Morley_Stevenson_2018, Allart_Bourrier_Lovis_Ehrenreich_Aceituno_Guijarro_Pepe_Sing_Spake_Wyttenbach_2019}. Ground-based and \textit{James Webb Space Telescope} (JWST) observations have further revealed the presence of an exosphere from excess metastable helium absorption in the leading and trailing tails of the planet's orbit \citep{Allart_Bourrier_Lovis_Ehrenreich_Aceituno_Guijarro_Pepe_Sing_Spake_Wyttenbach_2019, Spake_Oklopcic_Hillenbrand_2021, Krishnamurthy_Carteret_Piaulet-Ghorayeb_Splinter_Doshi_Radica_Coulombe_Allart_Bourrier_Cowan_etal._2025}. Detailed atmospheric reconnaissance with transmission spectroscopy has revealed the presence of various molecules, including CO$_{2}$, H$_{2}$O, CH$_{4}$, SO$_{2}$, and NH$_{3}$ \citep{Dyrek_Min_Decin_Bouwman_Crouzet_Molliere_Lagage_Konings_Tremblin_Gudel_etal._2024, Sing_Rustamkulov_Thorngren_Barstow_Tremblin_Oliveira_Beck_Birkmann_Challener_Crouzet_etal._2024, Welbanks_Bell_Beatty_Line_Ohno_Fortney_Schlawin_Greene_Rauscher_McGill_etal._2024,  Krishnamurthy_Carteret_Piaulet-Ghorayeb_Splinter_Doshi_Radica_Coulombe_Allart_Bourrier_Cowan_etal._2025, Boldt-Christmas_Rains_Piskunov_Nortmann_Lesjak_Cont_Kochukhov_Hahlin_Lavail_Marquart_etal._2026}. These observations have also revealed asymmetry in the temperature, composition, and cloud coverage of the morning and evening limbs of the planet \citep{Murphy_Beatty_Schlawin_Bell_Line_Greene_Parmentier_Rauscher_Welbanks_Fortney_etal._2024, Murphy_Beatty_Schlawin_Bell_Radica_Kennedy_Mehta_Welbanks_Line_Parmentier_etal._2025}.


\begin{figure}[t!]
    \centering
    \includegraphics[width=1\linewidth]{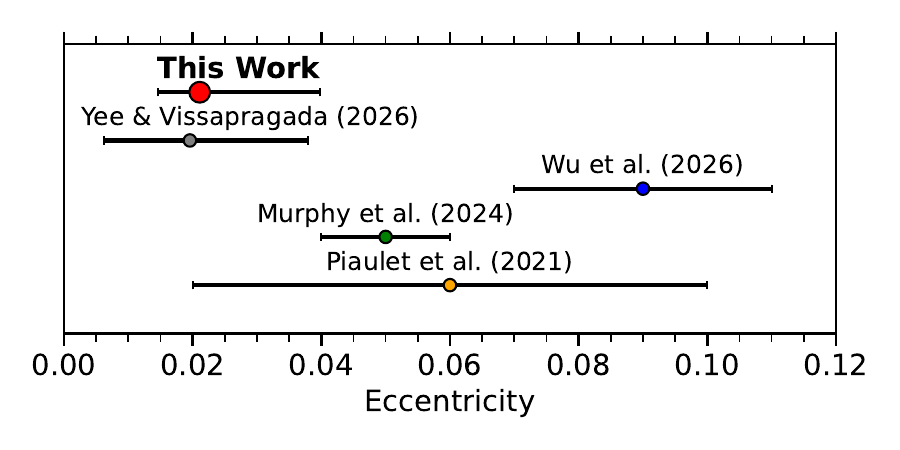}
    \caption{Comparison of the derived eccentricities for WASP-107\,b from \citet{Piaulet_Benneke_Rubenzahl_Howard_Lee_Thorngren_Angus_Peterson_Schlieder_Werner_etal._2021}, \citet{Murphy_Beatty_Schlawin_Bell_Line_Greene_Parmentier_Rauscher_Welbanks_Fortney_etal._2024}, \citet{Wu_Zhang_Ma_Chen_Wang_Liu_Yu_Chen_Ma_2026}, and \citet{Yee_Vissapragada_2026} to the value derived from our forthcoming joint fit analysis. Error bars for our work and \citet{Yee_Vissapragada_2026} directly use the results from the joint fit samples, while the remaining datasets assume a normal distribution from the reported eccentricities.}
    \label{fig:eccentricitiesfrompastliterature}
\end{figure}

Recent observations with the JWST have placed greater emphasis upon the notable depletion of methane observed on WASP-107\,b in transmission \citep{Dyrek_Min_Decin_Bouwman_Crouzet_Molliere_Lagage_Konings_Tremblin_Gudel_etal._2024, Sing_Rustamkulov_Thorngren_Barstow_Tremblin_Oliveira_Beck_Birkmann_Challener_Crouzet_etal._2024, Welbanks_Bell_Beatty_Line_Ohno_Fortney_Schlawin_Greene_Rauscher_McGill_etal._2024, Krishnamurthy_Carteret_Piaulet-Ghorayeb_Splinter_Doshi_Radica_Coulombe_Allart_Bourrier_Cowan_etal._2025, Yu_Glein_Thorngren_Murray_2026}. These observations imply that the planet's envelope is in chemical disequilibrium \citep{FortneyCH4}. For warm gas giants like WASP-107\,b, the observed depletion of CH$_{4}$ may therefore be caused by intense vertical mixing driven by a particularly hot interior \citep{FortneyCH4, Yu_Glein_Thorngren_Murray_2026}. The internal flux $F_{\mathrm{int}}$ is often parameterized in terms of the internal temperature $T_\mathrm{int}$, such that $F_{\mathrm{int}} = \sigma T_{\mathrm{int}}^{4}$. \citet{Sing_Rustamkulov_Thorngren_Barstow_Tremblin_Oliveira_Beck_Birkmann_Challener_Crouzet_etal._2024} previously reported an interior temperature of $T_{\mathrm{int}} = 460\pm40$K from the JWST NIRSpec transmission spectrum, while \citet{Welbanks_Bell_Beatty_Line_Ohno_Fortney_Schlawin_Greene_Rauscher_McGill_etal._2024} found a lower limit of $T_\mathrm{int} > 345$K using the panchromatic transmission of WASP-107\,b from a combination of HST/WFC3 and JWST NIRCam and MIRI observations.

The combined radial inflation and methane depletion of WASP-107\,b makes the planet appear far younger than it truly is. Young planets often have particularly large intrinsic temperatures due to leftover heat from gravitational contraction \citep{Thorngren_Gao_Fortney_2019, Schmidt_Thorngren_Schlaufman_2026}. Although recent work from \citet{Sun_XuesongWang_Gan_Mann_2022} suggests that WASP-107\,b may be part of the Argus young moving group with an age of $40-50$ Myr \citep{Zuckerman_2019}, gyrochronology from \citet{Piaulet_Benneke_Rubenzahl_Howard_Lee_Thorngren_Angus_Peterson_Schlieder_Werner_etal._2021} instead suggests an age of $3.4\pm0.7$ Gyr for the host star. 

If WASP-107\,b's interior is truly this hot, one theory suggests that the internal heat source may be fueled and maintained by an eccentric orbit and resulting tidal forces \citep{Bodenheimer_Lin_Mardling_2001}. WASP-107\,b is expected to have formed further from its current orbit before migrating inwards to its current location \citep{Piaulet_Benneke_Rubenzahl_Howard_Lee_Thorngren_Angus_Peterson_Schlieder_Werner_etal._2021}. Past migration is further supported by TESS and K2 transit photometry, which have suggested that the planet is on a highly oblique orbit around its host star \citep{Dai_Winn_2017, Rubenzahl_Dai_Howard_Chontos_Giacalone_Lubin_Rosenthal_Isaacson_Batalha_Crossfield_etal._2021}. RV measurements from CORALIE and HIRES furthermore indicate that the planet may host a residual nonzero eccentricity \citep{Piaulet_Benneke_Rubenzahl_Howard_Lee_Thorngren_Angus_Peterson_Schlieder_Werner_etal._2021, Murphy_Beatty_Schlawin_Bell_Line_Greene_Parmentier_Rauscher_Welbanks_Fortney_etal._2024}. Combining these factors thus points towards WASP-107\,b having underwent a high-eccentricity migration scenario partially induced by WASP-107\,c sometime in its past, and that the planet is being observed before it has fully circularized \citep{Yu_Dai_2024}. The remaining tidal dissipation may then drive the intense interior heating suggested by JWST transit spectroscopy, therefore sustaining the planet's inflated atmosphere and mass loss. 

\begin{figure}[t!]
    \centering
    \includegraphics[width=1\linewidth]{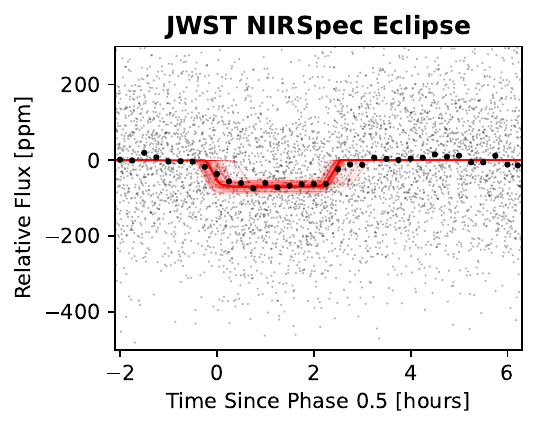}
    \caption{Sampled light curves from the posterior distribution of secondary eclipse light curves of WASP-107\,b, as derived using the \texttt{ExoTEDRF} reduction. The red curves indicate a random sample of eclipse curves, with the best fitting result shown in bold. JWST measurements that have been detrended with a linear trend with time and a Gaussian process model are shown in gray, and binned points are shown in black.}
    \label{fig:eclipse_samples}
\end{figure}

Although tidal dissipation may explain many facets of WASP-107\,b's atmospheric and orbital nature, there are a number of caveats to its implementation that remain uncertain. Most notably, a particularly low tidal quality factor $Q_{\mathrm{p}} \lesssim 10^{4}$ must be implied to reproduce the estimated degree of interior heating from eccentricity tides alone \citep[e.g.,][]{Piaulet_Benneke_Rubenzahl_Howard_Lee_Thorngren_Angus_Peterson_Schlieder_Werner_etal._2021, Welbanks_Bell_Beatty_Line_Ohno_Fortney_Schlawin_Greene_Rauscher_McGill_etal._2024, batygin2025tidescurrentsunravelingmechanism, Wu_Zhang_Ma_Chen_Wang_Liu_Yu_Chen_Ma_2026, Yee_Vissapragada_2026}. While these values of $Q_{\mathrm{p}}$ are physically feasible for terrestrial planets and ice giants like Neptune \citep{1966Icar....5..375G, 1974ApJ...193..477T, Millholland_2019, Welbanks_Bell_Beatty_Line_Ohno_Fortney_Schlawin_Greene_Rauscher_McGill_etal._2024, 2025SoSyR..59....6W}, they are unexpected for planets of WASP-107\,b's mass, radius, and insolation \citep{Quinn_White_Latham_Buchhave_Torres_Stefanik_Berlind_Bieryla_Calkins_Esquerdo_etal._2014, 2016CeMDA.126..145L, Bonomo_Desidera_Benatti_Borsa_Crespi_Damasso_Lanza_Sozzetti_Lodato_Marzari_etal._2017, Mahmud_Penev_Schussler_2023, Fan_Liu_2026}. Additionally, sustaining the degree of tidal heating requires that the planet remain eccentric. Tidal dissipation enforces orbital circularization on timescales considerably shorter than the age of WASP-107\,b when assuming particularly low tidal quality factors \citep{Piaulet_Benneke_Rubenzahl_Howard_Lee_Thorngren_Angus_Peterson_Schlieder_Werner_etal._2021, Murphy_Beatty_Schlawin_Bell_Line_Greene_Parmentier_Rauscher_Welbanks_Fortney_etal._2024, batygin2025tidescurrentsunravelingmechanism}. Therefore, if the planet were to remain highly eccentric, it would require frequent gravitational perturbations. Simulations performed by \citet{batygin2025tidescurrentsunravelingmechanism} have indicated that the dynamical configuration of WASP-107\,c cannot sustain a highly eccentric orbit on WASP-107\,b through continuous perturbations without fine-tuned parameters. Additionally, Kozai-Lidov cycles \citep{Lidov_1962, Kozai_1962, Shevchenko_2017} induced by WASP-107\,c are likely suppressed by general relativistic apsidal precession \citep{Piaulet_Benneke_Rubenzahl_Howard_Lee_Thorngren_Angus_Peterson_Schlieder_Werner_etal._2021}. As such, perturbations from the 2nd planet are unlikely to explain the planet's inferred heat flux or radial inflation. 

By constraining WASP-107\,b's eccentricity, we can further investigate the degree to which ongoing tidal dissipation is responsible for the planet's interior heat budget and radial inflation. If a significantly nonzero eccentricity is derived for WASP-107\,b ($e\gtrsim 0.1$), tides may indeed be the cause of the planet's inflation and methane depletion. However, if the planet's eccentricity is found to be quite small($e\lesssim0.1$), unrealistically small $Q_{\mathrm{p}}$ values must be enforced if tidal heating were the only interior heat source, therefore lending further support to additional heat mechanisms within the planet's interior. 

Considerable disagreement remains in the inferred values of WASP-107 b's eccentricity (Figure \ref{fig:eccentricitiesfrompastliterature}). Past joint fits with transit and RV data by \citet{Piaulet_Benneke_Rubenzahl_Howard_Lee_Thorngren_Angus_Peterson_Schlieder_Werner_etal._2021} and \citet{Murphy_Beatty_Schlawin_Bell_Line_Greene_Parmentier_Rauscher_Welbanks_Fortney_etal._2024} found that WASP-107\,b hosted a small but nonzero eccentricity of $e = 0.06\pm0.04$ and $e= 0.05\pm0.01$, respectively. More recently, two notable works with vastly different constraints on $e$ have been published. \citet{Wu_Zhang_Ma_Chen_Wang_Liu_Yu_Chen_Ma_2026} used JWST secondary eclipse observations of WASP-107\,b in conjunction with transit and RV data, reporting an eccentricity of $e = 0.09\pm0.02$ with a $95\%$ lower limit of $e>0.06$. This result supports the idea that tidal dissipation provides much of the energy behind the planet's inflation and interior heat budget. However, independent RV constraints with MAROON-X observations as reported by \citet{Yee_Vissapragada_2026} provide a 95.5\% upper limit to the eccentricity of WASP-107\,b at 0.052, suggesting that the planet's inflation and degree of interior heating cannot be explained by tidal dissipation. The degree of variation between these works reinforces the need for further analysis of WASP-107\,b's orbital dynamics.

In this work, we investigate the nature of WASP-107\,b's orbtial dynamics and inflation by performing a joint fit using WASP-107\,b's secondary eclipse as measured by the NIRSpec instrument on the JWST, RV data from CORALIE, HIRES, and MAROON-X, and transit data from the JWST and TESS. Section \ref{sec:observations} outlines the observations used and the reduction methods implemented for our joint fit, highlighting especially how the planet's eccentricity is extracted. In Section \ref{sec:jointfit}, we summarize the major results of our joint fit and discuss their various implications in Section \ref{sec:discussion}. Notably, we find that although the planet's current eccentricity is likely unsuitable to actively fuel a large intrinsic temperature for WASP-107\,b, the planet's active dynamical history and past migration may have generated and stored incredibly large amounts of energy in the planet's interior, and that the current inflation and $T_{\mathrm{int}}$ we see today is a result of ongoing dissipation over long cooling timescales.





\section{Data Observations \& Reductions}\label{sec:observations}

We provide a revision of the planet's orbital and physical parameters by jointly fitting the current suite of existing transit, RV, and eclipse data. In the subsections below, we describe the methods through which the data were reduced.

\subsection{Eclipse Data}
A single eclipse of WASP-107\,b was observed with the JWST as part of the GTO 1201 (PI: Lafrenière) program on June 26th, 2024 using the NIRSpec instrument with the G395M filter in BOTS mode \citep{2022A&A...661A..80J, 2022A&A...661A..83B}. The visit was a continuous exposure of $\sim8.4$ hr centered on the approximate center of the predicted mid-eclipse time. 

We perform our reduction of the WASP-107\,b time-series observation using \texttt{exoTEDRF} \citep{2023MNRAS.524..835R, 2023Natur.614..670F, 2024JOSS....9.6898R, 2025ApJ...985L..10A}. We follow the procedure discussed in \citet{2025AJ....170..226C} and outline the major steps below.

The Stage 1 corrections are largely wrappers around existing steps of the STScl \texttt{jwst} data reduction pipeline \citep{Bushouse_Eisenhamer_Dencheva_Davies_Greenfield_Morrison_Hodge_Simon_Grumm_Droettboom_etal._2025}, including the subtraction of the superbias and dark frames, saturation detection, linearity correction, and cosmic-ray detection, which flags any pixels which deviate by more than 7$\sigma$ in the temporal axis. Additionally, the column-correlated 1/\textit{f} noise is corrected by subtracting the median of non-illuminated pixels from each column, excluding any bad pixels from each calculation to avoid column-dependent biases. For NIRSpec instruments in \texttt{exoTEDRF}, the 1/\textit{f} correction also doubles as a background subtraction to remove the faint zodiacal background signal. The Stage 1 reduction is concluded following the completion of the ramp fitting, which fits a slope to each pixel as a function of the group number.

In Stage 2, additional corrections are made on the data to prepare the results for spectral extraction. First, the wavelength solution of the TSO is first derived following the default STScl \texttt{jwst} pipeline steps. Following this, the 1/\textit{f} correction is repeated to remove any traces of residual noise, before flagging and interpolating remaining bad pixels using a 10$\sigma$ spatial and temporal outlier threshold. A principal component analysis (PCA) is then performed on the 2D detector frames to identify any tilt events or time-dependent trends which may impact the extracted light curves. The PCA reveals no notable trends, indicating that the detector was stable throughout the entirety of the TSO, and thus no components are removed. Finally, the trace of the light curve is calculated and the 1D spectral extraction is performed using a simple box aperture with a full width of 8 pixels. Figure \ref{fig:eclipse_samples} shows the posterior predictive samples for the \texttt{exoTEDRF} eclipse light curve from our joint-fit analysis. 



\begin{figure}[t!]
    \centering
    \includegraphics[width=1\linewidth]{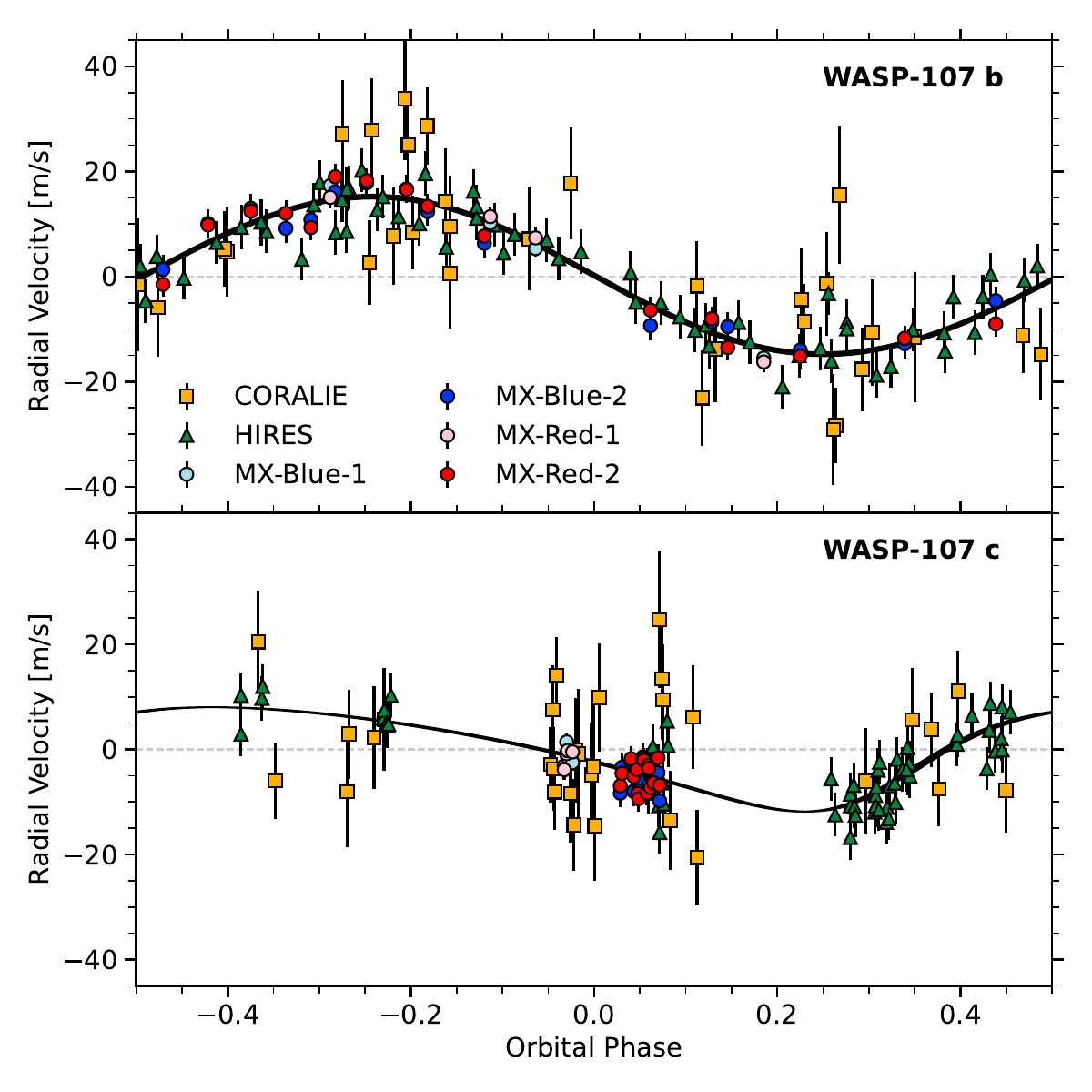}
    \caption{Radial Velocity data for the WASP-107 system as a function of each planet's orbital phase, with the other planet's signal removed in each axis. The best-fit model for each planet is shown in the black line.}
    \label{fig:rvdata}
\end{figure}

\subsection{Transit Data}


In addition to the eclipse data, transit data has been used to better constrain the planet's ephemeris, as the time and length of transit provide additional constrains on the orbital eccentricity and argument of periastron. NIRCam F444W, NIRCam F322W2, and MIRI LRS observations of WASP-107\,b's transit, captured as part of the JWST MANATEE program (GTO 1185, PI: Greene), were reduced and analyzed using \texttt{Eureka!} following the extraction parameters supplied by \citet{Welbanks_Bell_Beatty_Line_Ohno_Fortney_Schlawin_Greene_Rauscher_McGill_etal._2024, https://doi.org/10.5281/zenodo.10780448}. TESS transits from Sectors 10 and 91 were additionally used. We choose not to model the impact of Transit Timing Variations (TTVs) as orbital decay models are not strongly favored over linear models, and the impact from the outer planet WASP-107\,c is anticipated to be negligible \citep{Wu_Zhang_Ma_Chen_Wang_Liu_Yu_Chen_Ma_2026}.

\begin{table}[ht!]
\scriptsize
    \centering{
    \begin{tabular}{l|c}
    
    \textbf{Parameter} & \textbf{Posterior} \\ \hline
    $P_{\mathrm{b}}$ (days)                                  & $5.72148766 \pm 0.00000008$           \\
    $T_{\mathrm{c,b}}$ $_{\mathrm{(BJD_{TBD}-2457000)}}$                                      & $584.32989942 \pm 0.000032$        \\
        $R_{\mathrm{p}}/R_{\mathrm{*}}$                                     & $ 0.1436\pm0.0001$                 \\
    $\sqrt{e}\cos(\omega)$                                  & $ 0.096^{+ 0.019 }_{- 0.030 }$         \\
    $\sqrt{e}\sin{\omega}$                                & $ 0.083^{+ 0.100}_{- 0.144 }$            \\
    b                                       & $ 0.155^{+ 0.014 }_{- 0.016 }$    \\
    $K_{\mathrm{b}}$ (m/s)                                   & $ 15.334^{+ 0.441 }_{- 0.454 }$     \\
    $P_{\mathrm{c}}$ (days)                                & $ 1091.009^{+ 13.61 }_{- 13.51 }$   \\
    $T_{\mathrm{c,c}}$ $_{\mathrm{(BJD_{TBD}-2457000)}}$                                    & $ 1545.793^{+ 53.489 }_{- 63.679 }$  \\
    $K_{\mathrm{c}}$ (m/s)                                     & $ 9.467^{+ 0.954 }_{- 0.925 }$       \\
    $\sqrt{e}\cos(\omega)_{\mathrm{c}}$                                 & $ -0.346^{+ 0.198 }_{- 0.14 }$       \\
    $\sqrt{e}\sin(\omega)_{\mathrm{c}}$                                 & $ -0.424^{+ 0.136 }_{- 0.101 }$   \\
    $\rho_{\mathrm{*}}$                                & $ 3.266^{+ 0.187 }_{- 0.236 }$   \\
    $f_{\mathrm{p}}/f_\mathrm{*}$           & $ 0.0033^{+ 0.0005 }_{- 0.0004 }$         \\
    \hline
    $R_{\mathrm{*}}$ ($R_{\odot}$)&  $0.65\pm0.015$ \\
    $M_{\mathrm{*}}$ ($M_{\odot}$)& $0.644^{+0.063}_{-0.066}$ \\
    $R_{\mathrm{p}}$ ($R_{\mathrm{J}}$)& $0.918^{+0.020}_{-0.021}$ \\
    $M_{\mathrm{p}}$ ($M_{\mathrm{J}}$) & $0.101^{+0.007}_{-0.008}$ \\

    $\rho_{\mathrm{p}}$ (g/cm$^{3}$) & $0.161^{+0.018}_{-0.016}$ \\
    
    $F_{\mathrm{p}}/F_\mathrm{*}$  (ppm) & $ 68.82^{+ 9.42 }_{- 9.04 }$   \\
    
    $e\cos(\omega)$                                   & $ 0.014^{+ 0.002 }_{- 0.002 }$       \\
    $e\sin(\omega)$                                   & $ 0.011^{+ 0.025 }_{- 0.019 }$    \\
    $e$                                    & $ 0.021^{+ 0.019 }_{- 0.006 }$   \\
    $\omega$    & $ 0.67^{+ 0.552 }_{- 1.177 }$    \\
    
    $a_{\mathrm{p}}/R_{\mathrm{*}}$ & $17.373^{+0.334}_{-0.440}$\\
    $a_{\mathrm{p}}$ (AU)& $0.0538^{+0.0017}_{-0.0018}$ \\ 
    $T_{\mathrm{eq}}$ (K) & $742^{+15}_{-14}$ \\
    \hline
    $M_{\mathrm{p}}\mathrm{sin}(i)_{\mathrm{c}}$ ($M_{\mathrm{J}}$)& $0.338\pm0.039$ \\
    $e_{\mathrm{c}}$                                  & $ 0.313^{+ 0.077 }_{- 0.078 }$   \\
    $\omega_{\mathrm{c}}$                                 & $ -2.246^{+ 0.396 }_{- 0.321 }$    \\
    $a_{\mathrm{p,c}}/R_{\mathrm{*}}$ & $589.857^{+12.517}_{-15.420}$ \\
    $a_{\mathrm{p,c}}$ (AU)& $1.783^{+0.0583}_{-0.0622}$ \\
    \hline
    $u_{\mathrm{F322W2}}$                         & $ 0.140^{+ 0.051 }_{- 0.089 }$      \\
    $u_{\mathrm{LRS}}$                               & $ 0.076^{+ 0.023 }_{- 0.046 }$        \\
    $u_{\mathrm{TESS}}$                                    & $ 0.370^{+ 0.086 }_{- 0.119 }$        \\
    $u_{\mathrm{F444W}}$                           & $ 0.105^{+ 0.024 }_{- 0.028 }$     \\
              \hline
    
    $\gamma_{\mathrm{HIRES}}$ (m/s)                         & $ 0.879^{+ 0.711 }_{- 0.718 }$       \\
    $\log(\sigma_{\mathrm{J,HIRES}})$                    & $ 1.39^{+ 0.115 }_{- 0.112 }$         \\
    $\gamma_{\mathrm{CORALIE}}$ (m/s)                        & $ 1.502^{+ 1.657 }_{- 1.853 }$        \\
    $\log(\sigma_{\mathrm{J,CORALIE}})$                   & $ -2.994^{+ 4.259 }_{- 4.927 }$    \\
    $\gamma_{\mathrm{MX-Blue-1}}$ (m/s)                      & $ -0.908^{+ 1.971 }_{- 1.768 }$     \\
    $\log(\sigma_{\mathrm{J,MX-Blue-1}})$                 & $ -1.891^{+ 2.575 }_{- 5.469 }$       \\
    $\gamma_{\mathrm{MX-Blue-2}}$ (m/s)                     & $ -0.549^{+ 2.046 }_{- 1.829 }$       \\
    $\log(\sigma_{\mathrm{J,MX-Blue-2}})$                 & $ 0.939^{+ 0.211 }_{- 0.206 }$       \\
    $\gamma_{\mathrm{MX-Red-1}}$ (m/s)                      & $ -1.107^{+ 1.95 }_{- 1.764 }$     \\
    $\log(\sigma_{\mathrm{J,MX-Red-1}})$                   & $ -4.419^{+ 3.654 }_{- 3.879 }$    \\
    $\gamma_{\mathrm{MX-Red-2}}$ (m/s)                       & $ -0.517^{+ 2.000 }_{- 1.935 }$    \\
    $\log(\sigma_{\mathrm{J,MX-Red-2}})$                  & $ 0.845^{+ 0.251 }_{- 0.263 }$     \\
    \hline
    $\log(a_{\mathrm{gran}})$  (log[ppm]) & $ 1.705^{+ 0.043 }_{- 0.045 }$         \\
    $\log(t_{\mathrm{gran}})$ (log[min])    & $ 0.95^{+ 0.109 }_{- 0.117 }$     \\      \hline     
    \end{tabular} }

    \caption{\label{tab:cool} Fitted and derived parameters for the WASP-107 system from our joint-fit analysis. $T_{\mathrm{eq}}$ was derived assuming $T_{\mathrm{*}} = 4425 \pm 70$ K \citep{Piaulet_Benneke_Rubenzahl_Howard_Lee_Thorngren_Angus_Peterson_Schlieder_Werner_etal._2021}.}
\end{table}

\subsection{Radial Velocity Measurements}

To improve the constraints on WASP-107\,b's orbital dynamics, we include the existing RV measurements of the WASP-107 system in our joint-fit analysis. We utilize 31 CORALIE observations originally reported by \citet{Anderson_Collier_Cameron_Delrez_Doyle_Gillon_Hellier_Jehin_Lendl_Maxted_Madhusudhan_etal._2017}, 60 HIRES observations published in \citet{Piaulet_Benneke_Rubenzahl_Howard_Lee_Thorngren_Angus_Peterson_Schlieder_Werner_etal._2021}, and 20 additional MAROON-X RV measurements from \citet{Yee_Vissapragada_2026}. For each RV instrument, we fit an independent offset and jitter term to account for underestimated instrumental uncertainties. Additionally, we separately treat each MAROON-X arm and observing run as separate instruments to allow for different offsets between runs \citep{MAROONXOffsets_Basant2025}. The best-fitting RV model for the WASP-107 system from our joint fit is shown in Figure \ref{fig:rvdata}

\section{Joint Fit Results}\label{sec:jointfit}

We jointly fit the reduced transit and eclipse light curves and RV measurements using the \texttt{exoplanet} package \citep{Exoplanet_Joss}, closely following the procedure outlined in \citet{Yee_Vissapragada_2026} with the same variable priors. The transit model utilizes a quadratic limb-darkened model \citep{Exoplanet_Agol20}, with the limb-darkening coefficients parameterized in terms of $q_1,\,q_2$ from \citet{Exoplanet_Kipping13}. For the JWST transit observations, we simultaneously detrended against the same parameters as in \citet{Welbanks_Bell_Beatty_Line_Ohno_Fortney_Schlawin_Greene_Rauscher_McGill_etal._2024}, while for the eclipse observation we allowed for a linear trend with time. Additionally, the RV data follows a standard two-body Keplerian model to account for the impact of the long-period gas giant WASP-107\,c. The timing and length of the secondary eclipse is modeled from the eccentricity $e$ and argument of periastron $\omega$, which are parameterized as $\sqrt{e}\mathrm{cos}(\omega)$ and $\sqrt{e}\mathrm{sin}(\omega)$ in the posterior fit.

Stellar activity and granulation are known to impact the quality of data retrievals by modulating the signal in a way that is difficult to treat \citep[e.g.,][]{Chiavassa_Caldas_Selsis_Leconte_Paris_Borde_Magic_Collet_Asplund_2017, Sarkar_Argyriou_Vandenbussche_Papageorgiou_Pascale_2018, Pereira_Campante_Cunha_Faria_Santos_Barros_Demangeon_Kuszlewicz_Corsaro_2019, Barros_Demangeon_Diaz_Cabrera_Santos_Faria_Pereira_2020, Bruno_Deleuil_2021}. Transit observations of WASP-107\,b have previously noted the presence of stellar faculae and sunspots on the host star that are misaligned with the planet's orbital period \citep{Mo_nik_2017,Dai_Winn_2017, Murphy_Beatty_Schlawin_Bell_Radica_Kennedy_Mehta_Welbanks_Line_Parmentier_etal._2025}. Additionally, large flux variations on the scale of hundreds of ppm have previously been observed outside of the planet's occultations from past JWST data. Such modulations are consistent with granulation noise, where turbulent convection within the host star drives hotter materials from the deep layers to the stellar photosphere \citep[e.g.,][]{Tschernitz_2025}.

The stochastic nature of granulation noise may be reproduced by a Gaussian Process (GP) with a simple harmonic oscillator kernel, as they both have the same functional form. To more accurately account for time-correlated noise in the eclipse data, we incorporate a GP in our joint-fit following \citet{Coulombe_Radica_Benneke_DAoust_Dang_Cowan_Parmentier_Albert_Lafreniere_Taylor_etal._2025}, using the celerite Python package \citep{Foreman_Mackey_2017} with a simple harmonic oscillator kernel of the following form:

\begin{equation}
    S(\omega) = \sqrt{\frac{2}{\pi}}\frac{S_{0}\omega_{0}^{4}}{(\omega^{2}-\omega_{0}^{2})^{2}+\omega_{0}^{2}\omega^{2}/Q^{2}}
\end{equation}

where $S(\omega)$ is the power spectral density, $S_{0}$ is the signal amplitude, $\omega_{0}$ is the characteristic frequency, and $Q$ is the quality factor. To reproduce the stochastic behavior of granulation, we set $Q=\frac{1}{\sqrt{2}}$ \citep{Foreman_Mackey_2017} and fit for the granulation amplitude $a_{\mathrm{gran}}=\sqrt{\sqrt{2}S_{0}\omega_{0}}$ and granulation timescale $\tau_{\mathrm{gran}}=2\pi/\omega_{0}$, with uniform priors following \citep{Coulombe_Radica_Benneke_DAoust_Dang_Cowan_Parmentier_Albert_Lafreniere_Taylor_etal._2025} in addition to the orbital parameters outlined above.

\begin{figure}[t!]
    \centering
    \includegraphics[width=1\linewidth]{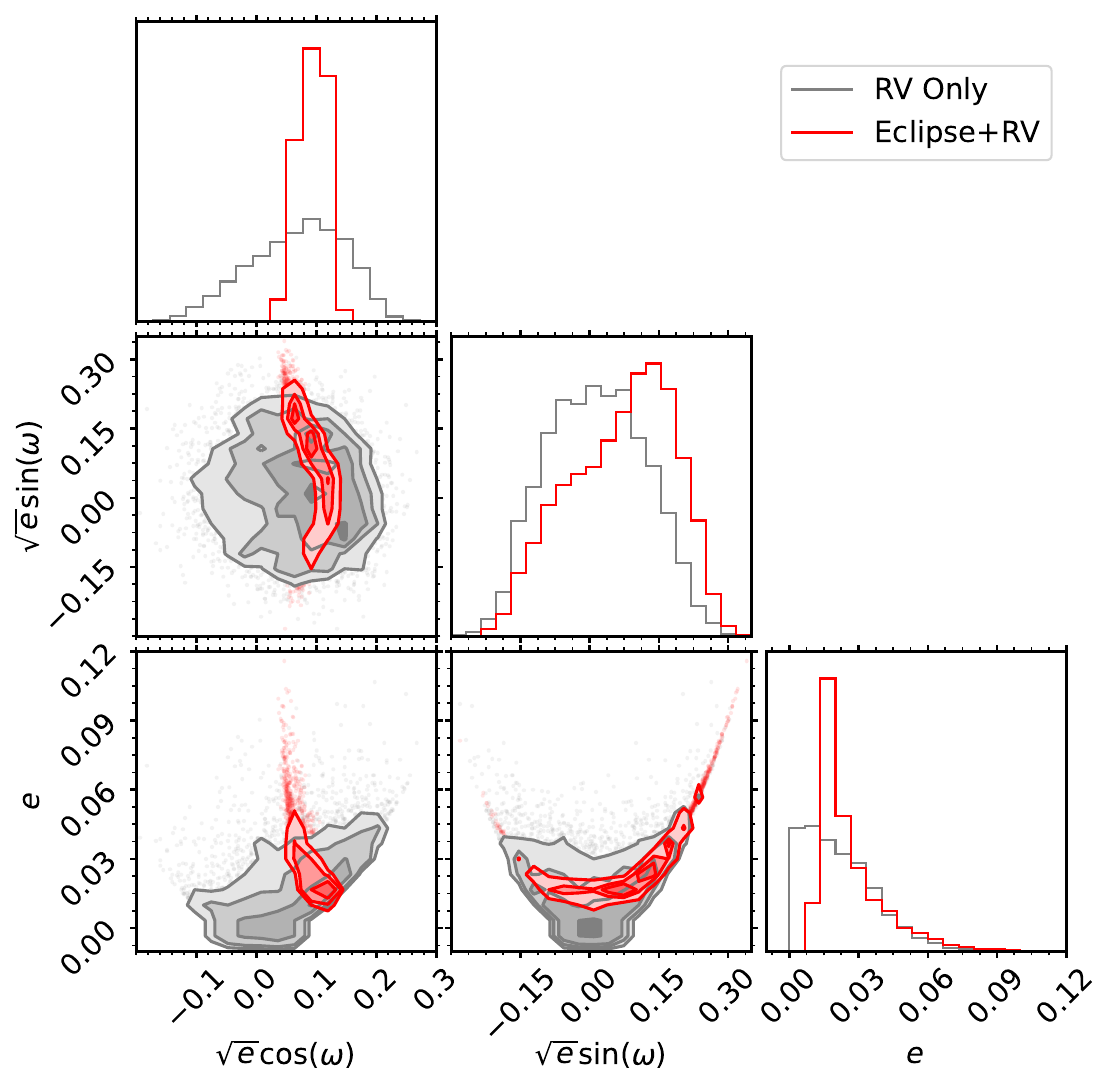}
    \caption{Corner plot showing the posterior distribution for $\sqrt{e}\cos{(\omega)}$, $\sqrt{e}\sin{(\omega)}$ and $e$ as derived from a joint-fit analysis both with an without the inclusion of the JWST eclipse data. The samples for the RV Only fits are sourced from \citet{Yee_Vissapragada_2026}.}
    \label{fig:eccentricitycornerplot}
\end{figure}


The posterior probability distributions of the fitted parameters are estimated using a No U-Turn Sampler \citep{NUTS_Hoffman}, which is an adaptive Hamilton Monte Carlo (HMC) as implemented into \texttt{pymc} \citep{PyMC}. Four parallel HMC chains are run, and convergence is assessed by ensuring an effective sample size of $>$1,000, and that the rank-normalized $\hat{R}$ statistic is below 1.002. From the estimated posteriors on $\sqrt{e}\mathrm{cos(\omega)}$ and $\sqrt{e}\mathrm{sin}(\omega)$, we may derive the constraints for $e\mathrm{cos}(\omega)$, $e\mathrm{sin}(\omega)$, $e$ and $\omega$, and begin investigating how the orbital dynamics of WASP-107\,b impact the planet's composition and degree of tidal heating. Figure \ref{fig:eccentricitycornerplot} shows the derived posterior distributions for $\sqrt{e}\mathrm{cos}(\omega)$, $\sqrt{e}\mathrm{sin}(\omega)$ and $e$ when performing a joint-fit analysis both with and without the use of the JWST eclipse data.


\begin{figure*}[t!]
    \centering
    \includegraphics[width=0.8\linewidth]{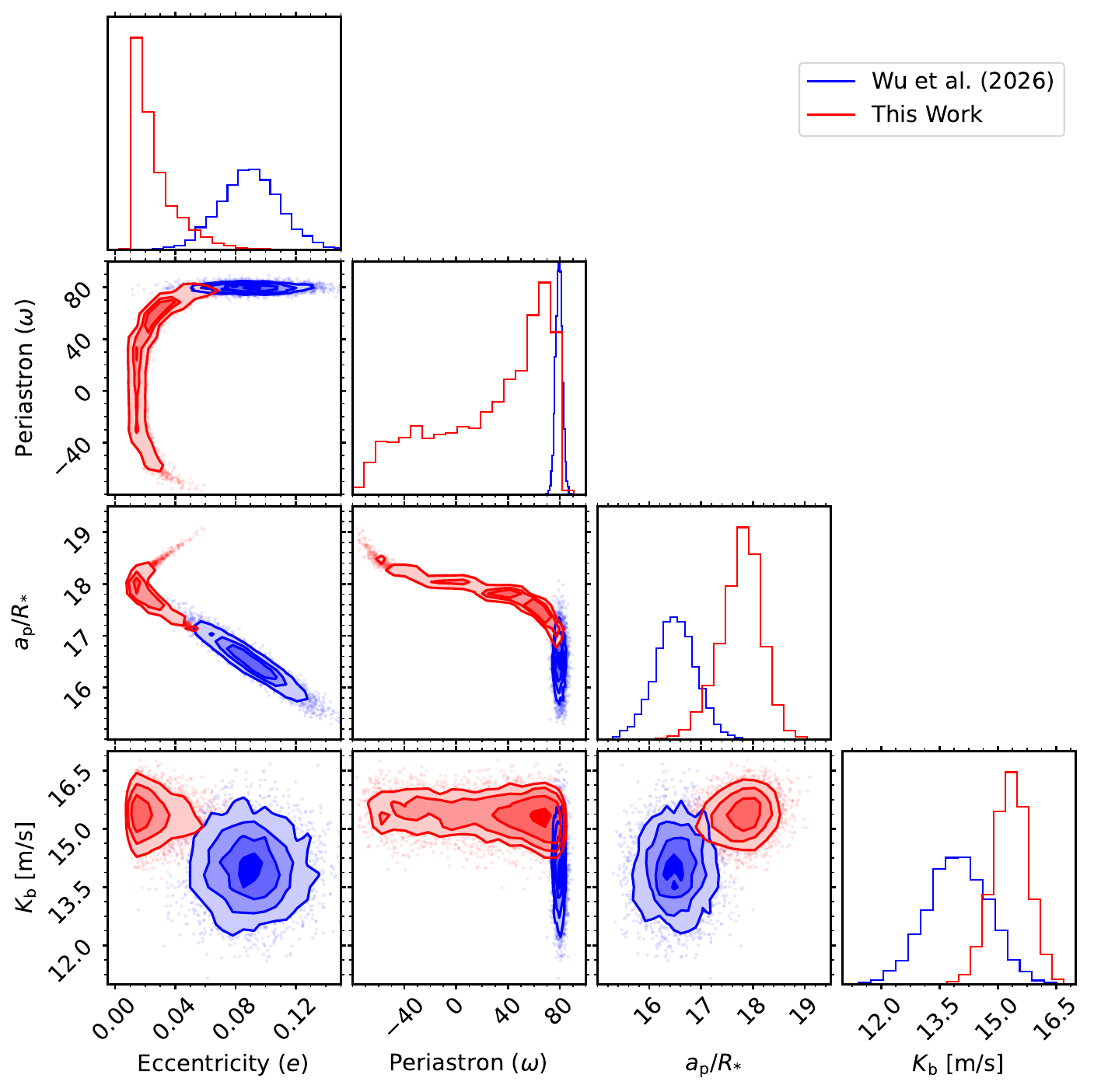}
    \caption{Corner plot showing the posterior distributions of $e$, $\omega$, $a_{\mathrm{p}}/R_{\mathrm{*}}$, and $K_{\mathrm{b}}$ from our joint fit compared to a simulated posterior using the values derived from \citet{Wu_Zhang_Ma_Chen_Wang_Liu_Yu_Chen_Ma_2026}. }
    \label{fig:eccentricitycomparison}
\end{figure*}

With the inclusion of the \texttt{exoTEDRF} eclipse reduction, our joint-fit results constrain a white-light eclipse depth of $69\pm9$ ppm and an eccentricity of $0.021^{+0.019}_{-0.006}$, in strong agreement with the results from \citet{Yee_Vissapragada_2026} and the eccentricity tabulated from past Spitzer eclipse data \citep{Deming_Kreidberg_2026}. Because the mid-eclipse time strongly constrains $\sqrt{e}\cos{(\omega)}$ compared with the RV-only results, and the eclipse is not centered at orbital phase 0.5, these observations strongly rule out a perfectly circular orbit where $e = 0$, with a 99.9\% lower limit of $e > 0.01$. However, the $\sqrt{e}\sin(\omega)$ component is less well-constrained due to the significant granulation noise preventing a precise measurement of the eclipse duration. Thus, our upper limits on eccentricity remain similar to those obtained from the RV data alone by \citep{Yee_Vissapragada_2026}, with a 99.9\% upper limit of $e < 0.10$.

\subsection{Comparison to past literature}\label{sec:comparison}


\citet{Wu_Zhang_Ma_Chen_Wang_Liu_Yu_Chen_Ma_2026} have previously performed a similar joint fit analysis of WASP-107\,b's orbital parameters, using the same transit and eclipse data but without the MAROON-X RV constraints originally discussed in \citet{Yee_Vissapragada_2026}. In their analysis, they report an eccentricity of $0.09\pm0.02$ with a lower $99.7\%$ limit of $e > 0.04$, in disagreement with the results shown here (Figure \ref{fig:eccentricitycomparison}). The disagreement between the two reported eccentricities is largely a result of different occultation lengths. Although both joint fits find a similar time for the planet's ingress, the orbital solution calculated by \citet{Wu_Zhang_Ma_Chen_Wang_Liu_Yu_Chen_Ma_2026} favors an occultation length $\sim 30$ minutes longer than the value derived here, therefore sampling a larger range of values for $\sqrt{e}\sin(\omega)$.

In addition to the use of MAROON-X RV data, the joint fit provided in our work employs the use of a \texttt{celerite} GP to account for time-correlated noise in the eclipse data. By fitting for the apparent temporal variation in the NIRSpec eclipse data, we can more accurately account for red noise in the light curve and weigh the RV and eclipse datasets properly. Repeating our joint fit without inclusion of the \texttt{celerite} GP, the posterior distribution of our best-fitting light curves is bimodal and includes a large eccentricity solution in agreement with the results found by \citet{Wu_Zhang_Ma_Chen_Wang_Liu_Yu_Chen_Ma_2026}, though this longer eclipse node is disfavoured when compared to the solution with a shorter eclipse length. Therefore, by including the MAROON-X data and correcting for the red noise with the inclusion of the GP, we can effectively rule out the longer eclipse chord and ascertain a much smaller eccentricity. Nevertheless, future eclipse observations may provide a more robust measurement of WASP-107\,b's eclipse length, and therefore lead to a more conclusive understanding of the planet's orbital configuration.

\begin{figure}[t!]
    \centering
    \includegraphics[width=1.0\linewidth]{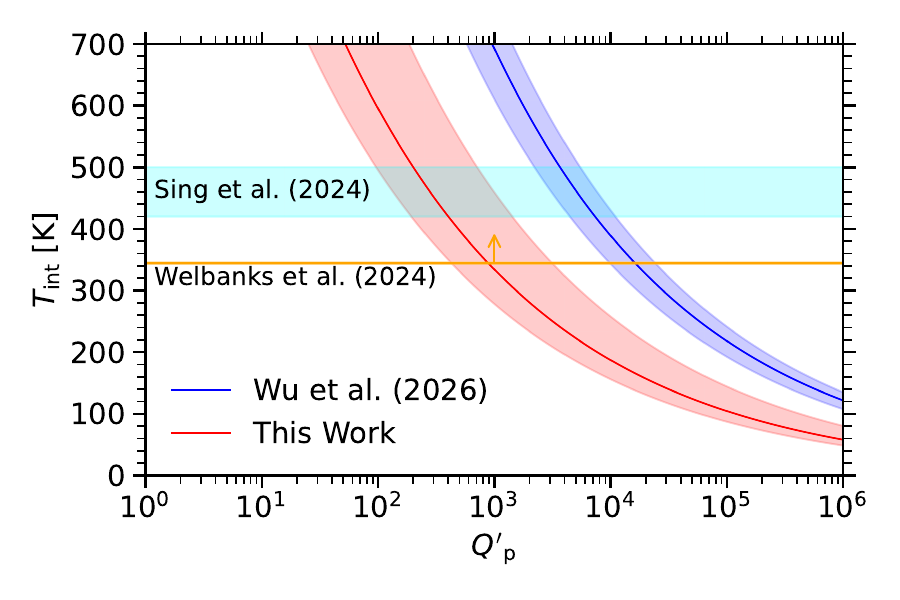}
    \caption{Derived interior temperature of WASP-107\,b from eccentricity tides (Equation \ref{eq:Ltide_e}), corresponding to the derived values for $e$ in \citet{Wu_Zhang_Ma_Chen_Wang_Liu_Yu_Chen_Ma_2026}, \citet{Yee_Vissapragada_2026}, and this work. The solid lines represent the results when using the median eccentricity, while the shaded regions enclose the $\pm1\sigma$ bounds on $e$ from each work. The values reported in Table \ref{tab:cool} are used for the remaining variables. The values of $T_{\mathrm{int}}$ reported in \citet{Sing_Rustamkulov_Thorngren_Barstow_Tremblin_Oliveira_Beck_Birkmann_Challener_Crouzet_etal._2024} and \citet{Welbanks_Bell_Beatty_Line_Ohno_Fortney_Schlawin_Greene_Rauscher_McGill_etal._2024} are shown.}
    \label{fig:Tint}
\end{figure}

\section{Discussion}\label{sec:discussion}

\subsection{Tidal Dissipation of WASP-107\,b} \label{sec:ecctides}

The low eccentricity derived here for WASP-107\,b brings into question whether ongoing eccentric tidal dissipation is the mechanism responsible for the planet's inflated radius and internal flux. The tidal luminosity due to eccentricity-driven dissipation for $e \leq 0.2$ is given by the following:

\begin{equation}
    L_{\mathrm{tide}}(e) = \frac{21\pi}{P}\frac{1}{Q'_{\mathrm{p}}} \frac{GM^{2}_{\mathrm{*}}}{R_{\mathrm{p}}}\Big( \frac{R_{\mathrm{p}}}{a_{\mathrm{p}}}\Big)^{6}e^{2}
\end{equation}\label{eq:Ltide_e}

\noindent where $P$ is the orbital period of the planet, $G$ as Newton's gravitational constant, $M_{\mathrm{*}}$ the mass of the star, $R_{\mathrm{p}}$ the planet's radius, and $a_{\mathrm{p}}$ its semi-major axis \citep{Leconte_2010, Wu_Zhang_Ma_Chen_Wang_Liu_Yu_Chen_Ma_2026, Yee_Vissapragada_2026}. $Q'_{\mathrm{p}} = \frac{Q_{\mathrm{p}}}{k_{\mathrm{2}}}$ is the modified tidal quality factor of the planet, which encapsulates the efficiency of a celestial body's energy dissipation. 

The tidal quality factor is inherently difficult to quantify as it may depend on a number of factors, including a planet's interior composition, density, and forcing frequency \citep{1966Icar....5..375G, Jacobson_Park_2025}. Although it is not possible to precisely characterize $Q'_{\mathrm{p}}$ for a given planet, broad estimates can be made based on a planet's inferred bulk composition. For example, the circularization timescales of Hot Jupiters suggest that $Q'_{\mathrm{p}} \sim 10^{5}-10^{6}$ on such worlds \citep{Quinn_White_Latham_Buchhave_Torres_Stefanik_Berlind_Bieryla_Calkins_Esquerdo_etal._2014, Bonomo_Desidera_Benatti_Borsa_Crespi_Damasso_Lanza_Sozzetti_Lodato_Marzari_etal._2017, Mahmud_Penev_Schussler_2023, Fan_Liu_2026}, while Jupiter's $Q'_\mathrm{p}$ is expected to be $\sim10^{5}$ \citep{2016CeMDA.126..145L}. Estimates for lower-mass worlds based on solar system observations of Uranus and Neptune, however, are far more diverse, ranging from $\sim 10^{5}$ \citep[e.g.,][]{James_Stixrude_2024, Naponiello_Bonomo_Mancini_Steinmeyer_Biazzo_Polychroni_Dorn_Turrini_Lanza_Sozzetti_etal._2025} to $\sim10^{3}$ \cite[e.g.,][]{Fuller_Luan_Quataert_2016, Nimmo_2023}.


Assuming a Jupiter-like $Q'_{\mathrm{p}}$ of $10^{5}$ and $e = 0.021$, we estimate that $L_{\mathrm{tide}}(e) = 2.91\times10^{24}$ erg/s ($L_\mathrm{tide}/L_{\mathrm{irr}} = 3.1\times10^{-4}$) using the values derived in this work, which is too small for significant radius inflation if the planet were solely enlarged through ongoing mechanisms \citep{2018AJ....155..214T, 2020ApJ...893...36K, Piaulet_Benneke_Rubenzahl_Howard_Lee_Thorngren_Angus_Peterson_Schlieder_Werner_etal._2021, batygin2025tidescurrentsunravelingmechanism}.

We can also directly calculate the internal temperature of WASP-107\,b as a function of $Q'_{\mathrm{p}}$ to determine the tidal quality factors under which $T_{\mathrm{int}}$ is consistent with \citet{Sing_Rustamkulov_Thorngren_Barstow_Tremblin_Oliveira_Beck_Birkmann_Challener_Crouzet_etal._2024} and \citet{Welbanks_Bell_Beatty_Line_Ohno_Fortney_Schlawin_Greene_Rauscher_McGill_etal._2024}. If we equate $L_{\mathrm{tide}}(e)$ to the net interior luminosity $L_{\mathrm{int}}$, we can isolate and solve for $T_{\mathrm{int}}$:

\begin{equation}
    L_{\mathrm{int}} = 4\pi R_{\mathrm{RCB}}^{2}\sigma T_{\mathrm{int}}^{4}
    \label{eq:Lintcalc}
\end{equation}

\noindent where $\sigma$ is the Stefan-Boltzmann constant and $R_{\mathrm{RCB}}$ is the radius of WASP-107\,b at the planet's radiative convective boundary \citep[RCB,][]{Thorngren_2025}. Although the RCB is not well constrained, deeper boundaries would significantly decrease the value of $L_\mathrm{int}$ and thus $L_{\mathrm{tide}}$, therefore enabling larger $Q'_{\mathrm{p}}$ values to be enforced. However, atmospheric retrievals performed by \citet{Welbanks_Bell_Beatty_Line_Ohno_Fortney_Schlawin_Greene_Rauscher_McGill_etal._2024} suggest that the boundary is relatively shallow. Furthermore, atmospheric models from \citet{Konings_Heinke_Baeyens_Hakim_Christiaens_Decin_2025} estimate the RCB to occur between 0.1-100 bars, depending on the exact value of $T_{\mathrm{int}}$. Taking the deepest value of 100 bars, we can roughly estimate the limit of $R_{\mathrm{RCB}}$ by approximating the upper H$_{2}$/He atmosphere of WASP-107\,b as an isothermic ideal gas in hydrostatic equilibrium with $T = 740\mathrm{K}$ \citep{Konings_Heinke_Baeyens_Hakim_Christiaens_Decin_2025}. Assuming that the radius derived in this work (0.918 $R_{\mathrm{J}}$) corresponds to an upper pressure limit of $\sim1\mathrm{mbar}$, we estimate that $R_{\mathrm{RCB}} \approx 0.8R_{\mathrm{J}}$.

\begin{figure*}[t!]
    \centering
    \includegraphics[width=1.0\linewidth]{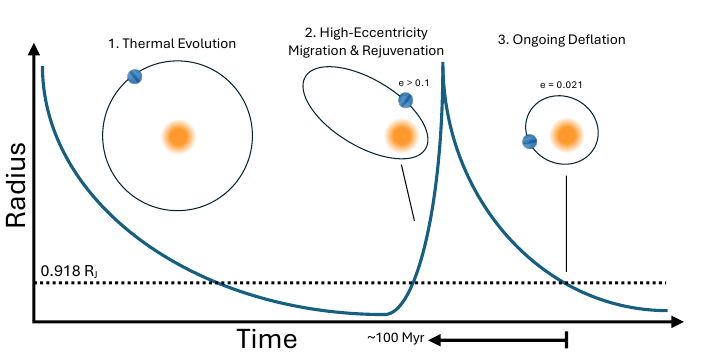}
    \caption{Schematic of WASP-107\,b's dynamical history assuming the planet underwent a recent high-eccentricity migration, resulting in the planet's reinflation. Features have been exaggerated for clarity.}
    \label{fig:Rejuvenation_Schematic}
\end{figure*}

Using the parameters derived in this work and our estimate for $R_{\mathrm{RCB}}$, we find that if ongoing eccentricity tides were the sole mechanism behind WASP-107\,b's internal heat flux, an incredibly low tidal quality factor of $Q'_{\mathrm{p}} \lesssim 10^{3}$ must be enforced, far lower than expected for gaseous planets (Figure \ref{fig:Tint}). Particularly low values of $Q'_{\mathrm{p}}$ are additionally disfavored by the rapid tidal circularization timescales that correspond to terrestrial values of $Q'_\mathrm{p}$ \citep{Sethi_Millholland_2025, batygin2025tidescurrentsunravelingmechanism}. At WASP-107\,b's current orbital distance, we estimate that the planet would entirely circularize within a few Myrs with $Q'_{\mathrm{p}} \approx 10^{3}$, in strong agreement with the results from \citet{batygin2025tidescurrentsunravelingmechanism}. If WASP-107\,b's tidal quality factor were indeed this low, we must be observing the planet in an incredibly short-lived phase towards the end of its migration. Therefore, while the small residual eccentricity observed today may be consistent with ongoing circularization, it cannot solely explain the degree of interior heating.





\subsection{``Rejuvenation'' of WASP-107\,b}

Considering the dynamical evolution of WASP-107\,b may elucidate the planet's nature. A recent migration event within the last few Myrs may lead to a sharp --- albeit short-lived --- increase in tidal dissipation. This event may have effectively reset the evolutionary clock of WASP-107\,b, resulting in it's intrinsically young appearance. This event, henceforth referred to as the planet's ``rejuvenation'', would explain the inflated radius we observed on WASP-107\,b today (Figure \ref{fig:Rejuvenation_Schematic}).


This theory of ongoing deflation is supported by a number of factors. Evolutionary models presented in \citet{Yu_Dai_2024} also found that WASP-107\,b's physical properties were consistent with a recent high-eccentricity migration, and additionally found that 500 Myr deflation timescales were expected for the planet post-migration. Furthermore, delayed circularization has been shown to be possible for other worlds that have undergone migration \citep{MILLER2009ApJ...702.1413M}. We may also consider the cooling timescales of gas giants post-formation, which are expected to follow long timescales \citep[e.g.,][]{1997ApJ...491..856B, BURROWS2007ApJ...661..502B, 2020A&A...637A..38P, 2021ApJ...920...85M}. Additionally, even in lieu of tidal forces, the radii of gas giants may also deflate over Gyr timescales post-formation \citep{2007ApJ...659.1661F}. Planets --- especially hot Jupiters --- may slow contraction or even undergo reinflation following an inwards migration if energy is deposited deep within the interior \citep{MILLER2009ApJ...702.1413M, Ibgui_Burrows_2009, Leconte_2010, Ibgui_2011, Glanz_Rozner_Perets_Grishin_2022}.

\begin{figure*}[t!]
    \centering
    \includegraphics[width=\linewidth]{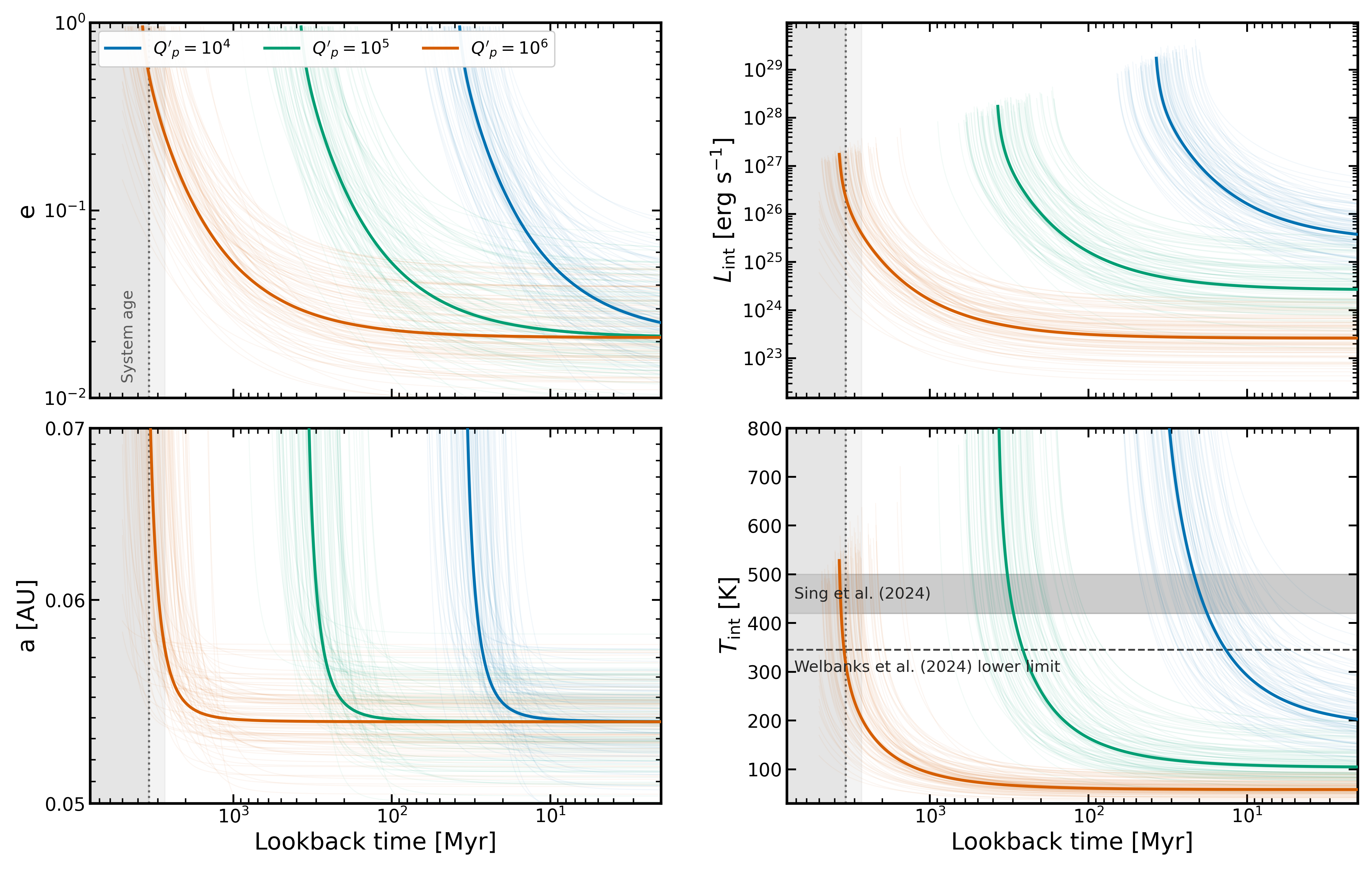}
    \caption{\textit{Left panels: }Simulated orbital evolution of WASP-107\,b under the influence of tidal eccentricity damping/circularization, looking back up to 3.4 Gyr (median stellar age, dotted line). We show 200 samples of the eccentricity (top panel), semi-major axis (bottom) evolution of the planet, integrating back from its current orbital parameters. Three sets of tracks are shown for $Q'_p$ of $10^4$, $10^5$, and $10^6$ in blue, green, and orange respectively, with the bold track corresponding to the median values. \textit{Right panels: } Internal luminosity $L_\mathrm{int}$ (top) and temperature $T_\mathrm{int}$ (bottom) at each time step in the model, assuming $L_\mathrm{int}=L_\mathrm{tide}$. Eccentricities of the order of $\sim 0.1$ reached about 30 Myr ago in the most dissipative scenarios (lowest $Q'
    _p$) are sufficient to match the internal temperature values inferred from transmission spectroscopy (horizontal band and line).}
    \label{fig:orbital_evolution}
\end{figure*}

Given the short circularization timescale of WASP-107\,b on its current close-in and eccentric orbit relative to the 3.4 Gyr stellar age, the planet may have experienced a recent planet-planet scattering event \citep{Yu_Dai_2024}, which could also be connected to the high eccentricity measured for WASP-107\,c.  We use the constraints from the joint RV and transit fit on the planet's orbital parameters, as well as the stellar mass and radius estimates, to perform simulations of the dynamical evolution of WASP-107\,b to its present-day orbital distance, following the methodology presented in \citet{Piaulet_Benneke_Rubenzahl_Howard_Lee_Thorngren_Angus_Peterson_Schlieder_Werner_etal._2021}.

We use an updated version \texttt{retrotideMC} code \citep{Piaulet_Benneke_Rubenzahl_Howard_Lee_Thorngren_Angus_Peterson_Schlieder_Werner_etal._2021} to model the dynamical and luminosity tracks of the planet using Monte-Carlo sampling, from its present-day state. \texttt{retrotide} only accounts for the impact of stellar tides on eccentricity damping and orbital evolution, since previous calculations disfavored Kozai cycles as the source of the sustained eccentricity due to their suppression by GR precession \citep{Piaulet_Benneke_Rubenzahl_Howard_Lee_Thorngren_Angus_Peterson_Schlieder_Werner_etal._2021} -- and initially isolate the impact of eccentricity tides by neglecting the impact of obliquity on evolution. We update \texttt{retrotide} to use the constant-time-lag (CTL) equilibrium tide formalism   \citep{Hut_1981,Leconte_2010,Sethi_Millholland_2025}, rather than the previously-implemented constant-\textit{phase}-lag (CPL) formalism \citep{Jackson2009}. The CPL prescription truncates terms at $\mathcal{O}(e^2)$ leading to large errors at high eccentricity ($de/dt$ difference of 7\% at $e=0.1$, grows to near-two-fold at $e=0.3$).

An important distinction of the CTL framework is that $Q'_p$ is frequency-dependent -- which represents more dissipation for the higher-order harmonics appropriate for a gas envelope -- and we reference it to the orbital mean motion \citep{Sethi_Millholland_2025}. At low eccentricity, this leads to a tidal luminosity a factor of 3/2 larger than the subsequently-adopted CPL expression for a fixed $Q'_p$ (Section \ref{sec:ecctides}); the ratio remains within 25\% of 3/2 out to $e\simeq0.5$. Therefore, while we use the CTL method for the computation of the orbital tracks, we quote the $Q'_p$ values as $Q'_p=2/3 Q'_\mathrm{p,CTL}$ (see Fig. \ref{fig:orbital_evolution}).

When initializing the simulation, we sample all stellar and planetary parameters using Gaussian distributions, assuming the larger uncertainty where asymmetric error bars were obtained except for the eccentricity where we fold in the asymmetry in the posterior distribution into our orbital calculations. We compute three sets of simulations for three values of the modified tidal quality factor $Q'_p$ as sensitivity tests, and truncate the simulation when the eccentricity of WASP-107\,b reaches 0.95, since for $e>0.96$ the apoapsis of WASP-107\,b's orbit would overlap with the periastron distance of WASP-107\,c. We report the tidal luminosity at each point in our simulations (\citealp{Leconte_2010}, eq. (13)), and convert it to a $T_\mathrm{int}$ value assuming $L_\mathrm{tide}=L_\mathrm{int}$ and $R_\mathrm{RCB}=0.8 R_J$. Our model predicts that eccentricities of the order of $\sim0.1$, large enough to explain the estimated internal heat flux responsible for the measured atmospheric abundances, may have been reached as early as $\sim 20$ Myr ago for the highest-dissipation case covered in our simulations, though such results require notably low tidal quality factors (Fig. \ref{fig:orbital_evolution}). 


\begin{figure}[t!]
    \centering
    \includegraphics[width=1\linewidth]{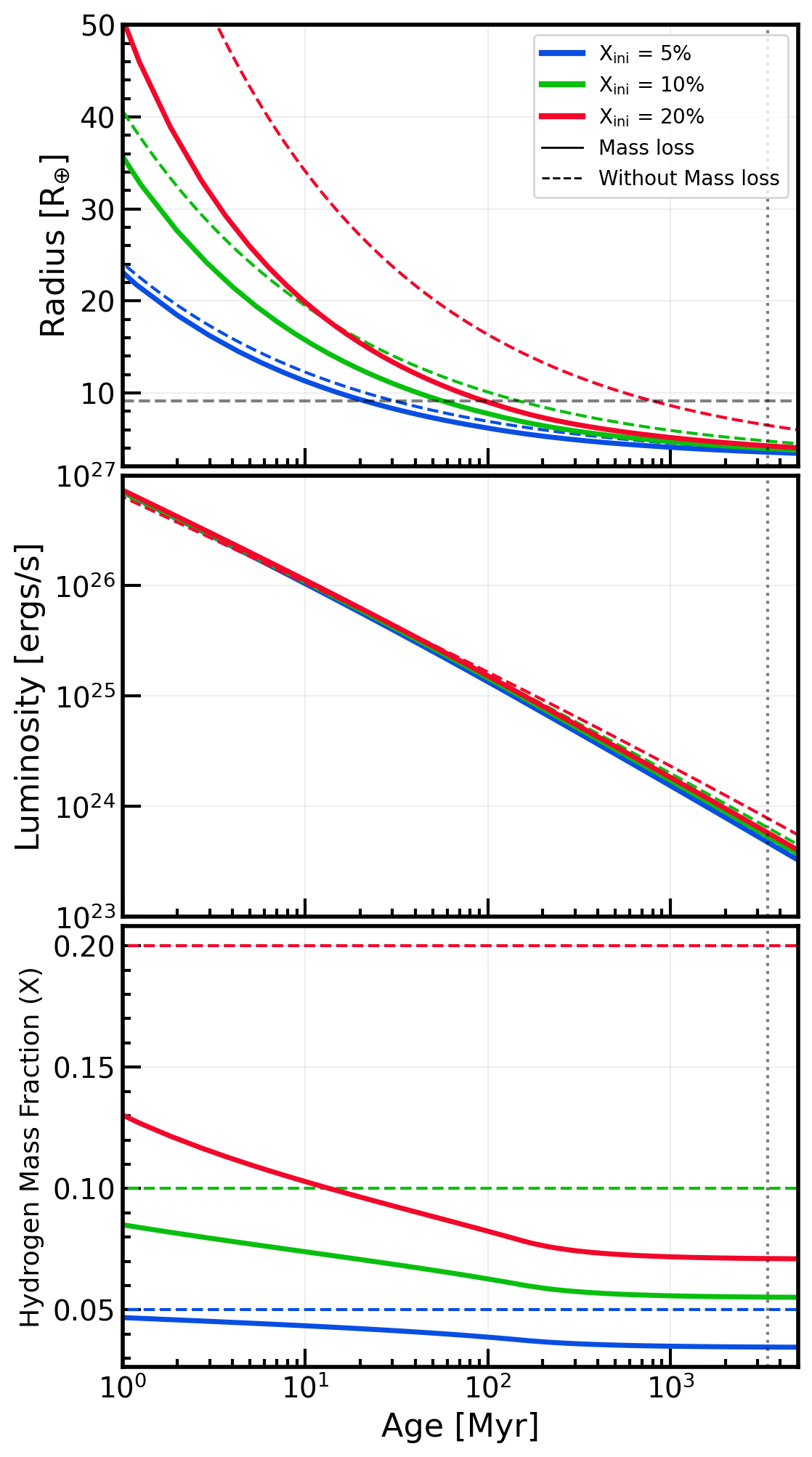}
    \caption{Semi-analytical evolutionary models of WASP-107\,b showing the evolution of radius (top panel), luminosity (middle panel), and atmospheric mass fraction $X$ (bottom panel). The solid and dashed curves represent models with and without atmospheric mass loss, respectively, initialized with H/He envelope mass fractions of 5\%, 10\%, and 20\%. Their initial core masses are adjusted independently to reproduce the same present-day total planetary mass. Consequently, models with the same initial envelope mass fraction can have different initial radii. Each model achieves the observed radius of WASP-107\,b within $\sim 100$ Myr, indicating that our models are consistent with WASP 107 b having undergone a phase of ``rejuvenation'' due to tidal heating that re-set its evolutionary clock about 100 Myrs ago.} 
    
    \label{fig:wasp107bradiusevolutionmassfraction}
\end{figure}

\begin{figure*}[t!]
    \centering
    \includegraphics[width=1.0\linewidth]{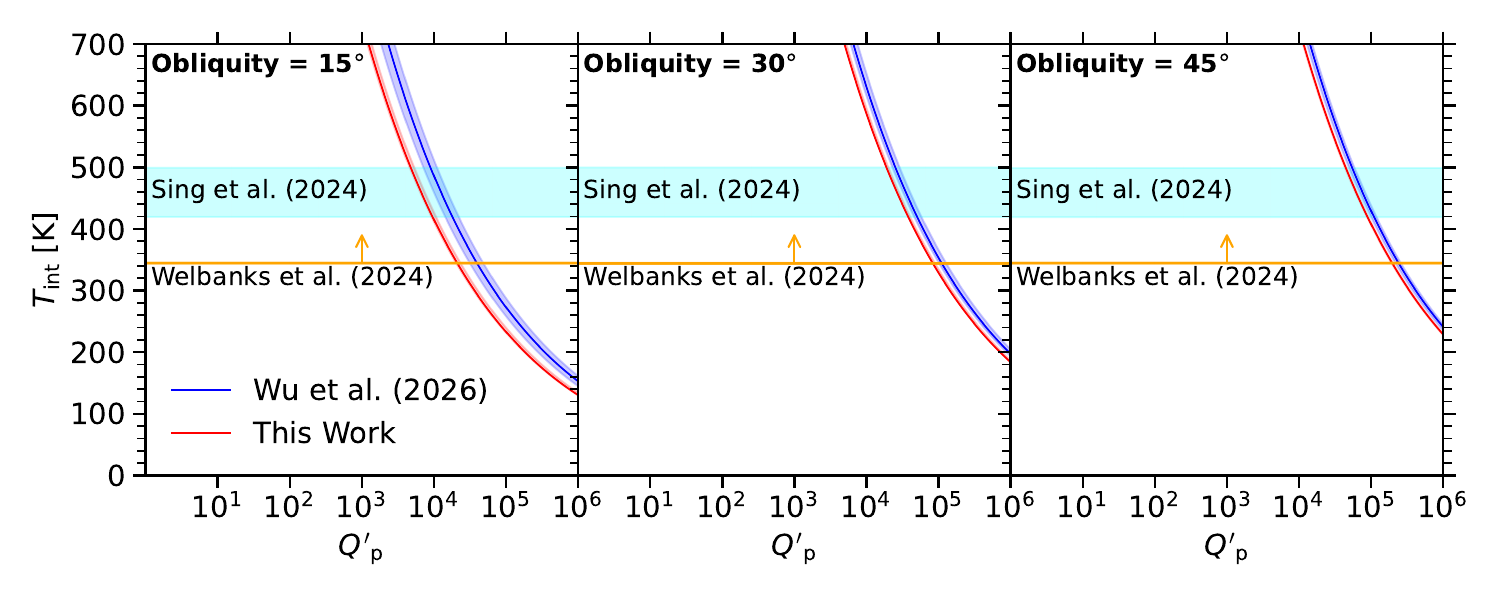}
    \caption{Derived interior temperature of WASP-107\,b obliquity-driven tides (Equation \ref{eq:Ltideobliquity}), corresponding to the derived values of $e$ in \citet{Wu_Zhang_Ma_Chen_Wang_Liu_Yu_Chen_Ma_2026}, and this work. Comparing these results to those shown in Figure \ref{fig:Tint} show that the inclusion of a non-zero axial tilt on WASP-107\,b may generate large intrinsic temperatures even under much smaller eccentricities. The solid lines represent the results when using the median eccentricities, while the shaded regions enclose the $\pm1\sigma$ bounds on $e$ from each work. The values reported in Table \ref{tab:cool} are used for the remaining variables. The values of $T_{\mathrm{int}}$ reported in \citet{Sing_Rustamkulov_Thorngren_Barstow_Tremblin_Oliveira_Beck_Birkmann_Challener_Crouzet_etal._2024} and \citet{Welbanks_Bell_Beatty_Line_Ohno_Fortney_Schlawin_Greene_Rauscher_McGill_etal._2024} are shown. The results from \citet{Yee_Vissapragada_2026} are omitted as they largely overlap with the results calculated when using the eccentricity derived in this work.}
    \label{fig:TintObliquity}
\end{figure*}

To further investigate this hypothesis, we ran semi-analytical evolutionary models for WASP-107\,b similar to those used in \citet{Rogers_Gupta_Owen_Schlichting_2021, Misener_Schulik_Schlichting_Owen_2025}. Specifically, we investigated the evolution with and without mass loss by choosing three baseline models with different atmospheric hydrogen and helium mass fractions given by $X$ = 5\%, 10\%, and 20\%. Motivated by the large planet mass, we only model mass-loss from photoevaporation \citep{Owen_Schlichting_2024, Misener_Schulik_Schlichting_Owen_2026}. Each planet's core is assumed to be composed of 33\% iron and 67\% silicate/rock. For planets experiencing mass loss, the initial mass is adjusted so that evolution yields the inferred mass of 32.11 $M_{\mathrm{\oplus}}$ after 3.4 Gyr. For models without mass loss, the core mass is calculated using $M_{\mathrm{core}}$ = 32.11 $M_{\mathrm{\oplus}} / (1 + X/100)$. To mimic the tidal heating and resulting ``rejuvenation'' of the planet, we initialize our models such that they have a short Kelvin-Helmholtz cooling timescales of 0.1 Myr, corresponding to large initial radii and high internal luminosities of the same order of magnitude as the values inferred from the orbital evolution modeling.

Our models support the idea that the planet's inflated radius cannot be a result of uninterrupted deflation post-formation. Despite starting off with very different hydrogen mass fractions, all three evolutionary models evolve to similar, Neptune-sized radii (3.6 $R_{\mathrm{\oplus}}$ - 4.2 $R_{\mathrm{\odot}}$) and comparable hydrogen mass fractions ($X$=3.4\%-6.8\%) (Figure \ref{fig:wasp107bradiusevolutionmassfraction}). Most importantly, all three baseline models reach radii similar to WASP-107\,b between 20 and 100 Myrs. This implies that the current radius of WASP-107\,b is difficult to explain after 3.4 Gyrs of thermal evolution and atmospheric loss. Invoking a high-eccentricity migration in the recent past of WASP-107\,b enables its radius to remain inflated.
These two considerations show that our models are consistent with WASP-107\,b having undergone a phase of ``rejuvenation'' due to tidal heating that re-set its evolutionary clock about 100 Myrs ago. 


\subsection{Alternative Explanations}
Our theory of rejuvenation is just one of many hypotheses that have been proposed to explain the nature of WASP-107\,b. In this section, we outline a number of other mechanisms through which WASP-107\,b may undergo strong interior heating, radial inflation, and methane depletion. 

\subsubsection{Interior Heating Mechanisms}

Regardless of whether the planet recently underwent a high eccentricity migration, the non-zero eccentricity derived here suggests that the planet has not yet circularized. While observations of WASP-107\,b's spot crossings have previously indicated that the planet's orbital plane is misaligned with the stellar spin axis \citep{Dai_Winn_2017, Rubenzahl_Dai_Howard_Chontos_Giacalone_Lubin_Rosenthal_Isaacson_Batalha_Crossfield_etal._2021, 2023AAS...24132301R}, whether the planet's rotational axis is also misaligned is not yet known. Previous work has suggested that that obliquity tides, arising from the planet's axial tilt, can contribute significantly to the internal heat flux \citep[e.g.,][]{Millholland_2019, 2019NatAs...3..424M, Millholland2020}. We can estimate the impact of combined eccentricity and obliquity tides using Equation 10 from \citet{Millholland_2019}:

\begin{equation}
    L_{\mathrm{tide}}(e,\epsilon) = \frac{2\times L_{\mathrm{tide}}(e)}{7e^{2}(1+\cos^{2}(\epsilon))}\big(\sin^{2}(\epsilon)+e^{2}(7+16\sin^{2}(\epsilon)) \big)
\end{equation}\label{eq:Ltideobliquity}

\noindent where $L_{\mathrm{tide}}(e)$ is derived in Equation \ref{eq:Ltideobliquity} and $\epsilon$ represents the angle between the planet's orbital and spin axes, also known as the planetary obliquity or axial tilt. Using this equation and repeating our analysis from Section \ref{sec:ecctides}, we can investigate the impact any residual obliquity would have on the interior temperature of WASP-107\,b. 

As the planet's obliquity increases, so too does the magnitude of obliquity tides. We find that the injection of an axial tilt greatly enhances the interior temperature and tidal luminosity of WASP-107\,b (Figure \ref{fig:TintObliquity}). This enables tidal quality factors of $Q'_{\mathrm{p}} \gtrsim 10^{4}$ for $\epsilon \sim 15^{\circ}$ and $Q'_{\mathrm{p}} \gtrsim 10^{5}$ for $\epsilon \sim 45^{\circ}$ to be assumed for the planet. While the presence of an axial tilt may independently reconcile the planet's intrinsic temperature and inflated radius, it's important to note that any leftover planetary obliquity faces the same challenges as a residual eccentricity, wherein the tilt should dampen relatively quickly, generally on timescales far shorter than orbital circularization \citep{Suar_Millholland_2025}. However, if the planet is in the final stages of a highly-eccentric migration, it may additionally retain some non-zero obliquity. Determining whether WASP-107\,b is oblique will require further observation, and potentially require the use of eclipse mapping \citep[e.g.,][]{Nikolov_Sainsbury-Martinez_2015, Rauscher_2017, Adams_Rauscher_2022, Poon_Bryan_Rein_Morley_Mace_Zhou_Bowler_2024}.

Another notable explanation in particular for WASP-107\,b's internal heating comes from \citet{batygin2025tidescurrentsunravelingmechanism}, who suggest that Ohmic Dissipation generated by the planet's magnetic field and partially ionized atmosphere may drive the planet's intrinsic luminosity and reproduce such an inflated radius \citep{Laughlin_Crismani_Adams_2011, Thorngren_Fortney_2018}. With Ohmic interior heating, tides are no longer required to supply the observed energy budget. This removes many constraints on $Q'_{\mathrm{p}}$ by enabling the nonzero eccentricity of WASP-107\,b to exist as a relic of slow, Gyr timescale circularizations under much larger tidal quality factors consistent with Hot Jupiters. 

\subsubsection{Radial Inflation}

While the inflation of WASP-107\,b is often attributed to the presence of an internal heat source, a number of properties are anticipated to result in the radial expansion of gas giants. Many dynamical characteristics are known to affect the inflated radii of hot Jupiters, including kinetic heating \citep{Guillot_Showman_2002}, thermal tides \citep{Arras_Socrates_2010}, turbulent burial of atmospheric heat \citep{Youdin_Mitchell_2010}, and vertical advection \citep{Tremblin_Chabrier_Mayne_Amundsen_Baraffe_Debras_Drummond_Manners_Fromang_2017, 2019A&A...632A.114S, Schneider_Carone_Decin_Jorgensen_Helling_2022}. These sources, however, coincide with a hot interior and high intrinsic temperature, and are unlikely to impact WASP-107\,b if its interior is not anomalously hot.

Alternatively, one explanation proposes that WASP-107\,b and other super-puff worlds harbor substantial H/He envelopes that have avoided runaway mass loss \citep[e.g.,][]{Tang_Fortney_Murray-Clay_Broome_2025}. Enhanced atmospheric metallicity may also delay atmospheric contraction, resulting in larger than expected radii \citep{BURROWS2007ApJ...661..502B}. Additionally, \citet{marston2026superpuffsdefycoreaccretion} recently determined that although radiogenic heating would insufficiently heat WASP-107\,b's interior, impacts with sub-planetary mass bodies may fuel large interior temperatures capable of sustaining short term inflation. Alternatively, the observed radii of super-puffs may also be a result of dusty outflows \citep{Wang_Dai_2019, Gao_Zhang_2020, Ohno_Tanaka_2021} or extended ring systems that increase the apparent radius in transit observations \citep{Akinsanmi_Santos_Faria_Oshagh_Barros_Santerne_Charnoz_2020, Piro_Vissapragada_2020, Ohno_Fortney_2022}.

\subsubsection{Methane Depletion}

\begin{figure}[t!]
    \centering
    \includegraphics[width=1\linewidth]{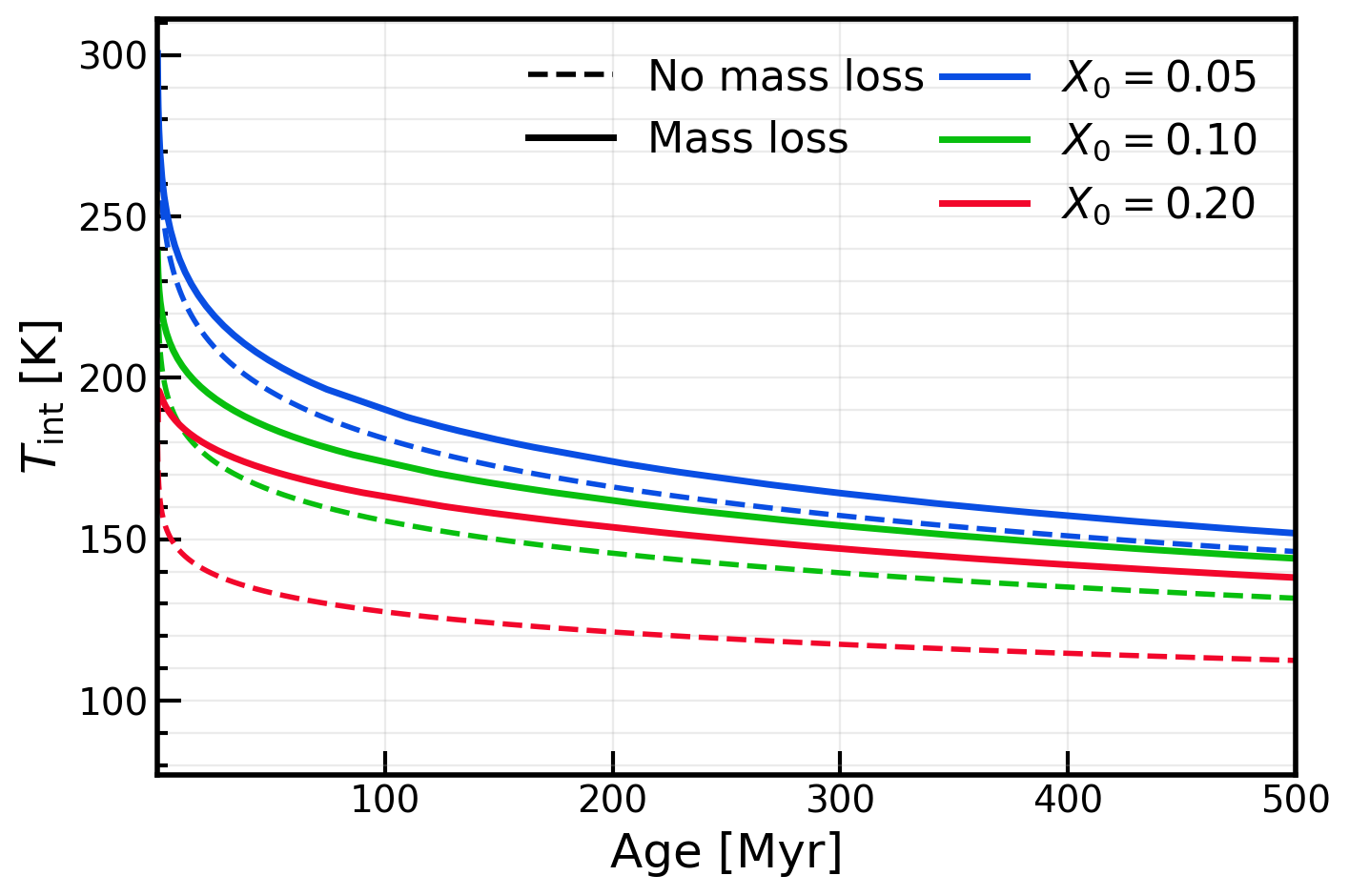}
    \caption{Intrinsic temperature of the evolutionary models shown in Figure \ref{fig:wasp107bradiusevolutionmassfraction}, calculated by converting the planet's luminosity to $T_{\mathrm{int}}$ using Equation \ref{eq:Lintcalc}. Despite the planet's reheating, each model cools to temperatures below the values of $T_{\mathrm{int}}$ inferred from the planet's transmission spectrum \citep{Sing_Rustamkulov_Thorngren_Barstow_Tremblin_Oliveira_Beck_Birkmann_Challener_Crouzet_etal._2024, Welbanks_Bell_Beatty_Line_Ohno_Fortney_Schlawin_Greene_Rauscher_McGill_etal._2024}.}
    \label{fig:wasp107btintevolution}
\end{figure}

One caveat of our rejuvenation model is that the simulated $T_{\mathrm{int}}$ achieved post-rejuvenation is still smaller than the values reported in past literature for every model (Figure \ref{fig:wasp107btintevolution}). However, it is important to note that these particularly high $T_{\mathrm{int}}$ values of $\sim400$\,K are inferred directly from the planet's methane depletion, which assumes that vertical mixing by a large intrinsic temperature is the dominating depletion mechanism \citep{Sing_Rustamkulov_Thorngren_Barstow_Tremblin_Oliveira_Beck_Birkmann_Challener_Crouzet_etal._2024, Welbanks_Bell_Beatty_Line_Ohno_Fortney_Schlawin_Greene_Rauscher_McGill_etal._2024}. Whether or not WASP-107\,b's hydrogen envelope would survive under such high intrinsic luminosities and core-powered mass loss is difficult to determine, and requires further investigation.

Atmospheric methane depletion may not solely be governed by the planet's interior temperature driving intense vertical mixing, therefore leading to overestimated bounds on $T_{\mathrm{int}}$ \citep{Yu_Glein_Thorngren_Murray_2026}. For example, catalytic destruction may drive photochemical depletion in the deeper layers of WASP-107\,b \citep{Benneke_Knutson_Lothringer_Crossfield_Moses_Morley_Kreidberg_Fulton_Dragomir_Howard_etal._2019}. Intense stellar flaring may additionally result in methane depletion in the upper atmospheres, especially around younger stars 
\citep{adams2026stellarflareshightint, louca2026longtermimpactstellarmdwarf}. Alternatively, WASP-107\,b may have formed in an environment with a low carbon-to-oxygen ratio \citep{2011ApJ...743L..16O}. Horizontal transport may furthermore lead to atmospheric heterogeneity that impacts the chemical abundances of various molecules, including methane \citep{Murphy_Beatty_Schlawin_Bell_Line_Greene_Parmentier_Rauscher_Welbanks_Fortney_etal._2024, Murphy_Beatty_Schlawin_Bell_Radica_Kennedy_Mehta_Welbanks_Line_Parmentier_etal._2025, Parmentier_2026}. The observed depletion in methane may also be a consequence of plane-parallel modeling, which deviates from the true nature of WASP-107\,b's extensive envelope (Rigby et al. in prep). Combining the impact of these various effects may account for the missing methane, leading to considerably smaller $T_{\mathrm{int}}$ requirements. 

\subsection{Future Work}

Further research is required to fully understand the dynamical history of WASP-107\,b. A number of factors may play a role in the planet's composition, inflation, and observed methane depletion. By jointly analyzing the NIRSpec emission spectrum of WASP-107\,b with existing transmission data, we may better understand the mechanisms that impact the planet's atmospheric composition. Furthermore, additional eclipse observations will constrain the planet's occultation length, resulting in a significantly improved estimation of the planet's eccentricity and periastron. MIRI LRS observations in particular may be utilized to refine our estimates of the planet's chemical abundances and modeling of the exact temperature-pressure profile. Future work should additionally investigate the dynamical evolution of WASP-107\,b in greater detail, encompassing the entirety of the planet's rejuvenation phase and subsequent deflation while accounting for tidal dissipation. Additionally, WASP-107's potential membership in the Argus young moving group should further be investigated, as this would imply a significant disagreement between the inferred age from prior gyrochronology \citep{Piaulet_Benneke_Rubenzahl_Howard_Lee_Thorngren_Angus_Peterson_Schlieder_Werner_etal._2021, Sun_XuesongWang_Gan_Mann_2022}.

\section{Conclusion} \label{sec:conclusion}
We present an updated joint fit analysis of the highly inflated super-puff WASP-107\,b by combining existing transit and radial velocity measurements with recently acquired secondary eclipse data from the JWST. Our analysis refines the value of WASP-107\,b's eccentricity to $e = 0.021^{+ 0.019 }_{- 0.006 }$, supporting the idea that the planet has not yet fully circularized. This eccentricity, while robustly non-zero, is nevertheless too small to provide sufficient interior heating through tidal dissipation alone without the assumption of an unphysically small tidal quality factor. If WASP-107\,b's high intrinsic temperature was indeed fueled by the planet's ongoing dynamics, additional sources of interior heating, such as obliquity tides or Ohmic dissipation, must be invoked in order to match the observed degree of interior heating. Alternatively, WASP-107\,b may have been rejuvenated by a recent high-eccentricity migration, resulting in the planet's intrinsically young appearance, inflated radius, and ongoing circularization. Although this model cannot entirely reconcile the inferred $T_{\mathrm{int}}$ of WASP-107\,b, additional mechanisms beyond intense vertical mixing may be responsible for the observed depletion in methane. Future eclipse observations of WASP-107\,b may further constrain the planet's occultation length, therefore refining measurements of the planet's orbital dynamics and evolutionary history. 

\section*{Acknowledgments}

This work made use of the NASA Exoplanet Archive, which is operated by the California Institute of Technology, under contract with NASA under the Exoplanet Exploration Program. C.M., N.C. and P.-A.R. acknowledge financial support from the University of Montreal, and C.M. further acknowledges financial support from Jean-Marc Lauzon. C.M., B.B., L.D., and P.-A.R. acknowledge financial support from the Natural Sciences and Engineering Research Council (NSERC) of Canada. This work was made with the support of the Institut Trottier de Recherche sur les Exoplanetes (IREx). This project was undertaken with the financial support of the Canadian Space Agency (CSA). C.P.-G. acknowledges support from the E. Margaret Burbidge Prize Postdoctoral Fellowship from the Brinson Foundation, and from the Suzuki Postdoctoral Fellowship. L.-P.C. acknowledges financial support from Mitacs through the Mitacs Accelerate program, in partnership with the Montreal Planetarium. J.S. acknowledges support from the Fonds de recherche du Québec Doctoral Research Scholarship. S.P.\ is funded by Courtois Scientific Vanguard Fund of the Courtois Foundation and acknowledges support from the Trottier Institute for Research on Exoplanets.

\section*{Data Availability}
The data presented in this article were obtained from the Mikulski Archive for Space Telescopes (MAST) at the Space Telescope Science Institute. The specific observations analyzed from JWST and TESS can be accessed via \dataset[doi: 10.17909/k1qr-3073]{https://doi.org/10.17909/k1qr-3073}. We used the following code resources in our data analysis: \texttt{astropy} \citep{astropy:2013, astropy:2018, astropy:2022}, \texttt{NumPy} \citep{harris2020array_numpy}, \texttt{matplotlib} \citep{matplotlib}, \verb|emcee| \citep{2013PASP..125..306F}, \texttt{exoTEDRF} \citep{2024JOSS....9.6898R}, \texttt{Eureka} \citep{Bell2022}, \texttt{Exoplanet} \citep{Exoplanet_Joss}, \texttt{SciPy} \citep{2020SciPy-NMeth}, and \texttt{celerite} \citep{Foreman_Mackey_2017}.

\begin{figure}[h!]
    \centering
    \includegraphics[width=0.5\linewidth]{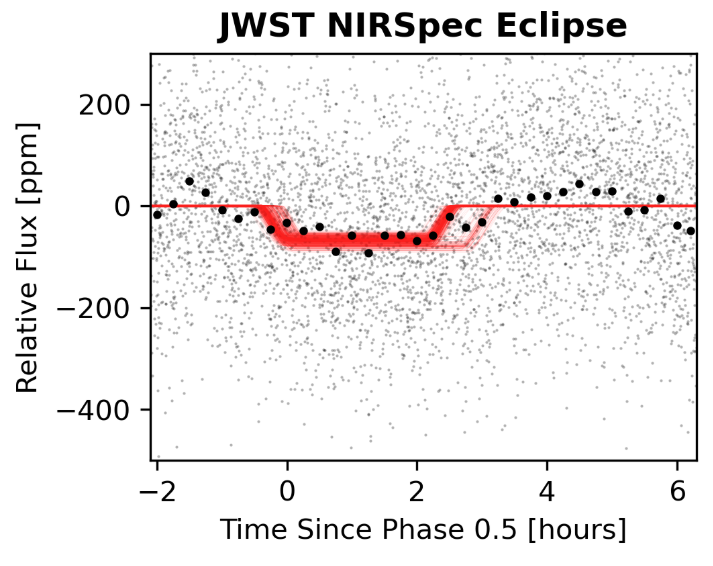}
    \caption{Posterior distribution of secondary eclipse light curves of WASP-107\,b, as derived using the \texttt{ExoTEDRF} reduction without a \texttt{celerite} GP. JWST measurements that have been detrended with a linear trend with time are shown in gray, and binned points are shown in black.}
    \label{fig:eclipse_bimodal}
\end{figure}

\appendix
Figure \ref{fig:eclipse_bimodal} shows the bimodal solution to the eclipse light curve when performing the joint fit without the additional use of a \texttt{celerite} GP. The length of the longer eclipse chord is $\geq 3$ hours, equivalent to the results found in \citet{Wu_Zhang_Ma_Chen_Wang_Liu_Yu_Chen_Ma_2026}. This chord is largely ruled out when including a \texttt{celerite} GP to detrend short-term flux variations. A stronger constraint on the eclipse length from future eclipse observations will provide a more robust estimate of the planet's eccentricity and orbital dynamics.

\begin{thebibliography}{}
\expandafter\ifx\csname natexlab\endcsname\relax\def\natexlab#1{#1}\fi
\providecommand{\url}[1]{\href{#1}{#1}}
\providecommand{\dodoi}[1]{doi:~\href{http://doi.org/#1}{\nolinkurl{#1}}}
\providecommand{\doeprint}[1]{\href{http://ascl.net/#1}{\nolinkurl{http://ascl.net/#1}}}
\providecommand{\doarXiv}[1]{\href{https://arxiv.org/abs/#1}{\nolinkurl{https://arxiv.org/abs/#1}}}

\bibitem[{O. Abril-Pla {et~al.}(2023)Abril-Pla, Andreani, Carroll, Dong, Fonnesbeck, Kochurov, Kumar, Lao, Luhmann, Martin, Osthege, Vieira, Wiecki, \& Zinkov}]{PyMC}
Abril-Pla, O., Andreani, V., Carroll, C., {et~al.} 2023, \bibinfo{title}{PyMC: a modern, and comprehensive probabilistic programming framework in Python,} PeerJ Computer Science, 9, e1516, \dodoi{10.7717/peerj-cs.1516}

\bibitem[{A.~D. Adams {\&} E. Rauscher(2022)Adams \& Rauscher}]{Adams_Rauscher_2022}
Adams, A.~D., \& Rauscher, E. 2022, \bibinfo{title}{The Sensitivity of Eclipse Mapping to Planetary Rotation,} The Astronomical Journal, 165, 24, \dodoi{10.3847/1538-3881/ac9f46}

\bibitem[{D. Adams {et~al.}(2026)Adams, Roy, Schlichting, \& Benneke}]{adams2026stellarflareshightint}
Adams, D., Roy, P.-A., Schlichting, H., \& Benneke, B. 2026, Stellar Flares Rather than High $T_{int}$ As Possible Cause for the Missing Methane in Young Exoplanets: The Case Study of V1298~Tau\,b, \doarXiv{2608.27576}

\bibitem[{E. {Agol} {et~al.}(2020){Agol}, {Luger}, \& {Foreman-Mackey}}]{Exoplanet_Agol20}
{Agol}, E., {Luger}, R., \& {Foreman-Mackey}, D. 2020, \bibinfo{title}{{Analytic Planetary Transit Light Curves and Derivatives for Stars with Polynomial Limb Darkening},} \aj, 159, 123, \dodoi{10.3847/1538-3881/ab4fee}

\bibitem[{E.-M. {Ahrer} {et~al.}(2025){Ahrer}, {Radica}, {Piaulet-Ghorayeb}, {Raul}, {Wiser}, {Welbanks}, {Acu{\~n}a}, {Allart}, {Coulombe}, {Louca}, {MacDonald}, {Saidel}, {Evans-Soma}, {Benneke}, {Christie}, {Beatty}, {Cadieux}, {Cloutier}, {Doyon}, {Fortney}, {Gagnebin}, {Gapp}, {Innes}, {Knutson}, {Komacek}, {Krissansen-Totton}, {Miguel}, {Pierrehumbert}, {Roy}, \& {Schlichting}}]{2025ApJ...985L..10A}
{Ahrer}, E.-M., {Radica}, M., {Piaulet-Ghorayeb}, C., {et~al.} 2025, \bibinfo{title}{{Escaping Helium and a Highly Muted Spectrum Suggest a Metal-enriched Atmosphere on Sub-Neptune GJ 3090 b from JWST Transit Spectroscopy},} \apjl, 985, L10, \dodoi{10.3847/2041-8213/add010}

\bibitem[{B. Akinsanmi {et~al.}(2020)Akinsanmi, Santos, Faria, Oshagh, Barros, Santerne, \& Charnoz}]{Akinsanmi_Santos_Faria_Oshagh_Barros_Santerne_Charnoz_2020}
Akinsanmi, B., Santos, N.~C., Faria, J.~P., {et~al.} 2020, \bibinfo{title}{Can planetary rings explain the extremely low density of HIP 41378 ��?} Astronomy \& Astrophysics, 635, L8, \dodoi{10.1051/0004-6361/202037618}

\bibitem[{R. Allart {et~al.}(2019)Allart, Bourrier, Lovis, Ehrenreich, Aceituno, Guijarro, Pepe, Sing, Spake, \& Wyttenbach}]{Allart_Bourrier_Lovis_Ehrenreich_Aceituno_Guijarro_Pepe_Sing_Spake_Wyttenbach_2019}
Allart, R., Bourrier, V., Lovis, C., {et~al.} 2019, \bibinfo{title}{High-resolution confirmation of an extended helium atmosphere around WASP-107b,} Astronomy \& Astrophysics, 623, A58, \dodoi{10.1051/0004-6361/201834917}

\bibitem[{D.~R. Anderson {et~al.}(2017)Anderson, Collier~Cameron, Delrez, Doyle, Gillon, Hellier, Jehin, Lendl, Maxted, Madhusudhan, Pepe, Pollacco, Queloz, Ségransan, Smalley, Smith, Triaud, Turner, Udry, \& West}]{Anderson_Collier_Cameron_Delrez_Doyle_Gillon_Hellier_Jehin_Lendl_Maxted_Madhusudhan_etal._2017}
Anderson, D.~R., Collier~Cameron, A., Delrez, L., {et~al.} 2017, \bibinfo{title}{The discoveries of WASP-91b, WASP-105b and WASP-107b: Two warm Jupiters and a planet in the transition region between ice giants and gas giants,} Astronomy \& Astrophysics, 604, A110, \dodoi{10.1051/0004-6361/201730439}

\bibitem[{P. Arras {\&} A. Socrates(2010)Arras \& Socrates}]{Arras_Socrates_2010}
Arras, P., \& Socrates, A. 2010, \bibinfo{title}{THERMAL TIDES IN FLUID EXTRASOLAR PLANETS,} The Astrophysical Journal, 714, 1, \dodoi{10.1088/0004-637X/714/1/1}

\bibitem[{{}{Astropy Collaboration} {et~al.}(2013){Astropy Collaboration}, {Robitaille}, {Tollerud}, {Greenfield}, {Droettboom}, {Bray}, {Aldcroft}, {Davis}, {Ginsburg}, {Price-Whelan}, {Kerzendorf}, {Conley}, {Crighton}, {Barbary}, {Muna}, {Ferguson}, {Grollier}, {Parikh}, {Nair}, {Unther}, {Deil}, {Woillez}, {Conseil}, {Kramer}, {Turner}, {Singer}, {Fox}, {Weaver}, {Zabalza}, {Edwards}, {Azalee Bostroem}, {Burke}, {Casey}, {Crawford}, {Dencheva}, {Ely}, {Jenness}, {Labrie}, {Lim}, {Pierfederici}, {Pontzen}, {Ptak}, {Refsdal}, {Servillat}, \& {Streicher}}]{astropy:2013}
{Astropy Collaboration}, {Robitaille}, T.~P., {Tollerud}, E.~J., {et~al.} 2013, \bibinfo{title}{{Astropy: A community Python package for astronomy},} \aap, 558, A33, \dodoi{10.1051/0004-6361/201322068}

\bibitem[{{}{Astropy Collaboration} {et~al.}(2018){Astropy Collaboration}, {Price-Whelan}, {Sip{\H{o}}cz}, {G{\"u}nther}, {Lim}, {Crawford}, {Conseil}, {Shupe}, {Craig}, {Dencheva}, {Ginsburg}, {Vand erPlas}, {Bradley}, {P{\'e}rez-Su{\'a}rez}, {de Val-Borro}, {Aldcroft}, {Cruz}, {Robitaille}, {Tollerud}, {Ardelean}, {Babej}, {Bach}, {Bachetti}, {Bakanov}, {Bamford}, {Barentsen}, {Barmby}, {Baumbach}, {Berry}, {Biscani}, {Boquien}, {Bostroem}, {Bouma}, {Brammer}, {Bray}, {Breytenbach}, {Buddelmeijer}, {Burke}, {Calderone}, {Cano Rodr{\'\i}guez}, {Cara}, {Cardoso}, {Cheedella}, {Copin}, {Corrales}, {Crichton}, {D'Avella}, {Deil}, {Depagne}, {Dietrich}, {Donath}, {Droettboom}, {Earl}, {Erben}, {Fabbro}, {Ferreira}, {Finethy}, {Fox}, {Garrison}, {Gibbons}, {Goldstein}, {Gommers}, {Greco}, {Greenfield}, {Groener}, {Grollier}, {Hagen}, {Hirst}, {Homeier}, {Horton}, {Hosseinzadeh}, {Hu}, {Hunkeler}, {Ivezi{\'c}}, {Jain}, {Jenness}, {Kanarek}, {Kendrew}, {Kern}, {Kerzendorf}, {Khvalko}, {King}, {Kirkby}, {Kulkarni},
  {Kumar}, {Lee}, {Lenz}, {Littlefair}, {Ma}, {Macleod}, {Mastropietro}, {McCully}, {Montagnac}, {Morris}, {Mueller}, {Mumford}, {Muna}, {Murphy}, {Nelson}, {Nguyen}, {Ninan}, {N{\"o}the}, {Ogaz}, {Oh}, {Parejko}, {Parley}, {Pascual}, {Patil}, {Patil}, {Plunkett}, {Prochaska}, {Rastogi}, {Reddy Janga}, {Sabater}, {Sakurikar}, {Seifert}, {Sherbert}, {Sherwood-Taylor}, {Shih}, {Sick}, {Silbiger}, {Singanamalla}, {Singer}, {Sladen}, {Sooley}, {Sornarajah}, {Streicher}, {Teuben}, {Thomas}, {Tremblay}, {Turner}, {Terr{\'o}n}, {van Kerkwijk}, {de la Vega}, {Watkins}, {Weaver}, {Whitmore}, {Woillez}, {Zabalza}, \& {Astropy Contributors}}]{astropy:2018}
{Astropy Collaboration}, {Price-Whelan}, A.~M., {Sip{\H{o}}cz}, B.~M., {et~al.} 2018, \bibinfo{title}{{The Astropy Project: Building an Open-science Project and Status of the v2.0 Core Package},} \aj, 156, 123, \dodoi{10.3847/1538-3881/aabc4f}

\bibitem[{{}{Astropy Collaboration} {et~al.}(2022){Astropy Collaboration}, {Price-Whelan}, {Lim}, {Earl}, {Starkman}, {Bradley}, {Shupe}, {Patil}, {Corrales}, {Brasseur}, {N{"o}the}, {Donath}, {Tollerud}, {Morris}, {Ginsburg}, {Vaher}, {Weaver}, {Tocknell}, {Jamieson}, {van Kerkwijk}, {Robitaille}, {Merry}, {Bachetti}, {G{"u}nther}, {Aldcroft}, {Alvarado-Montes}, {Archibald}, {B{'o}di}, {Bapat}, {Barentsen}, {Baz{'a}n}, {Biswas}, {Boquien}, {Burke}, {Cara}, {Cara}, {Conroy}, {Conseil}, {Craig}, {Cross}, {Cruz}, {D'Eugenio}, {Dencheva}, {Devillepoix}, {Dietrich}, {Eigenbrot}, {Erben}, {Ferreira}, {Foreman-Mackey}, {Fox}, {Freij}, {Garg}, {Geda}, {Glattly}, {Gondhalekar}, {Gordon}, {Grant}, {Greenfield}, {Groener}, {Guest}, {Gurovich}, {Handberg}, {Hart}, {Hatfield-Dodds}, {Homeier}, {Hosseinzadeh}, {Jenness}, {Jones}, {Joseph}, {Kalmbach}, {Karamehmetoglu}, {Ka{l}uszy{'n}ski}, {Kelley}, {Kern}, {Kerzendorf}, {Koch}, {Kulumani}, {Lee}, {Ly}, {Ma}, {MacBride}, {Maljaars}, {Muna}, {Murphy}, {Norman}, {O'Steen},
  {Oman}, {Pacifici}, {Pascual}, {Pascual-Granado}, {Patil}, {Perren}, {Pickering}, {Rastogi}, {Roulston}, {Ryan}, {Rykoff}, {Sabater}, {Sakurikar}, {Salgado}, {Sanghi}, {Saunders}, {Savchenko}, {Schwardt}, {Seifert-Eckert}, {Shih}, {Jain}, {Shukla}, {Sick}, {Simpson}, {Singanamalla}, {Singer}, {Singhal}, {Sinha}, {Sip{H{o}}cz}, {Spitler}, {Stansby}, {Streicher}, {{{S}}umak}, {Swinbank}, {Taranu}, {Tewary}, {Tremblay}, {Val-Borro}, {Van Kooten}, {Vasovi{'c}}, {Verma}, {de Miranda Cardoso}, {Williams}, {Wilson}, {Winkel}, {Wood-Vasey}, {Xue}, {Yoachim}, {Zhang}, {Zonca}, \& {Astropy Project Contributors}}]{astropy:2022}
{Astropy Collaboration}, {Price-Whelan}, A.~M., {Lim}, P.~L., {et~al.} 2022, \bibinfo{title}{{The Astropy Project: Sustaining and Growing a Community-oriented Open-source Project and the Latest Major Release (v5.0) of the Core Package},} \apj, 935, 167, \dodoi{10.3847/1538-4357/ac7c74}

\bibitem[{I. Baraffe {et~al.}(2003)Baraffe, Chabrier, Barman, Allard, \& Hauschildt}]{Baraffe_Chabrier_Barman_Allard_Hauschildt_2003}
Baraffe, I., Chabrier, G., Barman, T.~S., Allard, F., \& Hauschildt, P.~H. 2003, \bibinfo{title}{Evolutionary models for cool brown dwarfs and extrasolar giant planets. The case of HD 209458,} Astronomy \& Astrophysics, 402, 701–712, \dodoi{10.1051/0004-6361:20030252}

\bibitem[{K. {Barkaoui} {et~al.}(2024){Barkaoui}, {Pozuelos}, {Hellier}, {Smalley}, {Nielsen}, {Niraula}, {Gillon}, {de Wit}, {M{\"u}ller}, {Dorn}, {Helled}, {Jehin}, {Demory}, {Van Grootel}, {Soubkiou}, {Ghachoui}, {Anderson}, {Benkhaldoun}, {Bouchy}, {Burdanov}, {Delrez}, {Ducrot}, {Garcia}, {Jabiri}, {Lendl}, {Maxted}, {Murray}, {Pedersen}, {Queloz}, {Sebastian}, {Turner}, {Udry}, {Timmermans}, {Triaud}, \& {West}}]{2024NatAs...8..909B}
{Barkaoui}, K., {Pozuelos}, F.~J., {Hellier}, C., {et~al.} 2024, \bibinfo{title}{{An extended low-density atmosphere around the Jupiter-sized planet WASP-193 b},} Nature Astronomy, 8, 909, \dodoi{10.1038/s41550-024-02259-y}

\bibitem[{S.~C.~C. Barros {et~al.}(2020)Barros, Demangeon, Díaz, Cabrera, Santos, Faria, \& Pereira}]{Barros_Demangeon_Diaz_Cabrera_Santos_Faria_Pereira_2020}
Barros, S. C.~C., Demangeon, O., Díaz, R.~F., {et~al.} 2020, \bibinfo{title}{Improving transit characterisation with Gaussian process modelling of stellar variability,} Astronomy \& Astrophysics, 634, A75, \dodoi{10.1051/0004-6361/201936086}

\bibitem[{R. {Basant} {et~al.}(2025){Basant}, {Das}, {Bean}, {Luque}, {Seifahrt}, {Brady}, {Brown}, {St{\"u}rmer}, {Kasper}, \& {Stef{\'a}nsson}}]{MAROONXOffsets_Basant2025}
{Basant}, R., {Das}, T., {Bean}, J.~L., {et~al.} 2025, \bibinfo{title}{{Calibrating the Instrumental Drift in MAROON-X Using an Ensemble Analysis},} \aj, 169, 253, \dodoi{10.3847/1538-3881/adba48}

\bibitem[{K. Batygin(2025)Batygin}]{batygin2025tidescurrentsunravelingmechanism}
Batygin, K. 2025, From Tides to Currents: Unraveling the Mechanism That Powers WASP-107b's Internal Heat Flux, \doarXiv{2505.01581}

\bibitem[{T.~J. Bell {et~al.}(2022)Bell, Ahrer, Brande, Carter, Feinstein, {Guzman Caloca}, Mansfield, Zieba, Piaulet, Benneke, Filippazzo, May, Roy, Kreidberg, \& Stevenson}]{Bell2022}
Bell, T.~J., Ahrer, E.-M., Brande, J., {et~al.} 2022, \bibinfo{title}{Eureka!: An End-to-End Pipeline for JWST Time-Series Observations,} Journal of Open Source Software, 7, 4503, \dodoi{10.21105/joss.04503}

\bibitem[{B. Benneke {et~al.}(2019)Benneke, Knutson, Lothringer, Crossfield, Moses, Morley, Kreidberg, Fulton, Dragomir, Howard, Wong, Désert, McCullough, Kempton, Fortney, Gilliland, Deming, \& Kammer}]{Benneke_Knutson_Lothringer_Crossfield_Moses_Morley_Kreidberg_Fulton_Dragomir_Howard_etal._2019}
Benneke, B., Knutson, H.~A., Lothringer, J., {et~al.} 2019, \bibinfo{title}{A sub-Neptune exoplanet with a low-metallicity methane-depleted atmosphere and Mie-scattering clouds,} Nature Astronomy, 3, 813–821, \dodoi{10.1038/s41550-019-0800-5}

\bibitem[{S.~M. {Birkmann} {et~al.}(2022){Birkmann}, {Ferruit}, {Giardino}, {Nielsen}, {Garc{\'\i}a Mu{\~n}oz}, {Kendrew}, {Rauscher}, {Beck}, {Keyes}, {Valenti}, {Jakobsen}, {Dorner}, {Alves de Oliveira}, {Arribas}, {B{\"o}ker}, {Bunker}, {Charlot}, {de Marchi}, {Kumari}, {L{\'o}pez-Caniego}, {L{\"u}tzgendorf}, {Maiolino}, {Manjavacas}, {Marston}, {Moseley}, {Prizkal}, {Proffitt}, {Rawle}, {Rix}, {te Plate}, {Sabbi}, {Sirianni}, {Willott}, \& {Zeidler}}]{2022A&A...661A..83B}
{Birkmann}, S.~M., {Ferruit}, P., {Giardino}, G., {et~al.} 2022, \bibinfo{title}{{The Near-Infrared Spectrograph (NIRSpec) on the James Webb Space Telescope. IV. Capabilities and predicted performance for exoplanet characterization},} \aap, 661, A83, \dodoi{10.1051/0004-6361/202142592}

\bibitem[{P. Bodenheimer {et~al.}(2001)Bodenheimer, Lin, \& Mardling}]{Bodenheimer_Lin_Mardling_2001}
Bodenheimer, P., Lin, D. N.~C., \& Mardling, R.~A. 2001, \bibinfo{title}{On the Tidal Inflation of Short-Period ExtrasolarPlanets*,} The Astrophysical Journal, 548, 466, \dodoi{10.1086/318667}

\bibitem[{L. Boldt-Christmas {et~al.}(2026)Boldt-Christmas, Rains, Piskunov, Nortmann, Lesjak, Cont, Kochukhov, Hahlin, Lavail, Marquart, Heiter, Rengel, Shulyak, Yan, Hatzes, Nagel, Reiners, \& Seemann}]{Boldt-Christmas_Rains_Piskunov_Nortmann_Lesjak_Cont_Kochukhov_Hahlin_Lavail_Marquart_etal._2026}
Boldt-Christmas, L., Rains, A.~D., Piskunov, N., {et~al.} 2026, \bibinfo{title}{VLT/CRIRES+ observations of warm Neptune WASP-107 b: Challenges in detecting molecules with ground-based transmission spectroscopy of cooler and cloudy exoplanets,} Astronomy \& Astrophysics, 711, A254, \dodoi{10.1051/0004-6361/202556677}

\bibitem[{A.~S. Bonomo {et~al.}(2017)Bonomo, Desidera, Benatti, Borsa, Crespi, Damasso, Lanza, Sozzetti, Lodato, Marzari, Boccato, Claudi, Cosentino, Covino, Gratton, Maggio, Micela, Molinari, Pagano, Piotto, Poretti, Smareglia, Affer, Biazzo, Bignamini, Esposito, Giacobbe, Hébrard, Malavolta, Maldonado, Mancini, Martinez~Fiorenzano, Masiero, Nascimbeni, Pedani, Rainer, \& Scandariato}]{Bonomo_Desidera_Benatti_Borsa_Crespi_Damasso_Lanza_Sozzetti_Lodato_Marzari_etal._2017}
Bonomo, A.~S., Desidera, S., Benatti, S., {et~al.} 2017, \bibinfo{title}{The GAPS Programme with HARPS-N at TNG . XIV. Investigating giant planet migration history via improved eccentricity and mass determination for 231 transiting planets,} Astronomy and Astrophysics, 602, A107, \dodoi{10.1051/0004-6361/201629882}

\bibitem[{G. Bruno {\&} M. Deleuil(2021)Bruno \& Deleuil}]{Bruno_Deleuil_2021}
Bruno, G., \& Deleuil, M. 2021, \bibinfo{title}{Stellar activity and transits,} \dodoi{10.48550/arXiv.2104.06173}

\bibitem[{A. {Burrows} {et~al.}(2007){Burrows}, {Hubeny}, {Budaj}, \& {Hubbard}}]{BURROWS2007ApJ...661..502B}
{Burrows}, A., {Hubeny}, I., {Budaj}, J., \& {Hubbard}, W.~B. 2007, \bibinfo{title}{{Possible Solutions to the Radius Anomalies of Transiting Giant Planets},} \apj, 661, 502, \dodoi{10.1086/514326}

\bibitem[{A. {Burrows} {et~al.}(1997){Burrows}, {Marley}, {Hubbard}, {Lunine}, {Guillot}, {Saumon}, {Freedman}, {Sudarsky}, \& {Sharp}}]{1997ApJ...491..856B}
{Burrows}, A., {Marley}, M., {Hubbard}, W.~B., {et~al.} 1997, \bibinfo{title}{{A Nongray Theory of Extrasolar Giant Planets and Brown Dwarfs},} \apj, 491, 856, \dodoi{10.1086/305002}

\bibitem[{H. Bushouse {et~al.}(2025)Bushouse, Eisenhamer, Dencheva, Davies, Greenfield, Morrison, Hodge, Simon, Grumm, Droettboom, Slavich, Sosey, Pauly, Miller, Jedrzejewski, Hack, Davis, Crawford, Law, Gordon, Regan, Cara, MacDonald, Bradley, Shanahan, Jamieson, Teodoro, Williams, Pena-Guerrero, Graham, Molter, Brandt, Hayes, Cooper, Clarke, \& Filippazzo}]{Bushouse_Eisenhamer_Dencheva_Davies_Greenfield_Morrison_Hodge_Simon_Grumm_Droettboom_etal._2025}
Bushouse, H., Eisenhamer, J., Dencheva, N., {et~al.} 2025, JWST Calibration Pipeline, Zenodo, \dodoi{10.5281/zenodo.17515973}

\bibitem[{R.~P. {Butler} {et~al.}(1997){Butler}, {Marcy}, {Williams}, {Hauser}, \& {Shirts}}]{1997ApJ...474L.115B}
{Butler}, R.~P., {Marcy}, G.~W., {Williams}, E., {Hauser}, H., \& {Shirts}, P. 1997, \bibinfo{title}{{Three New ``51 Pegasi-Type'' Planets},} \apjl, 474, L115, \dodoi{10.1086/310444}

\bibitem[{D. {Charbonneau} {et~al.}(2000){Charbonneau}, {Brown}, {Latham}, \& {Mayor}}]{2000ApJ...529L..45C}
{Charbonneau}, D., {Brown}, T.~M., {Latham}, D.~W., \& {Mayor}, M. 2000, \bibinfo{title}{{Detection of Planetary Transits Across a Sun-like Star},} \apjl, 529, L45, \dodoi{10.1086/312457}

\bibitem[{A. Chiavassa {et~al.}(2017)Chiavassa, Caldas, Selsis, Leconte, Paris, Bordé, Magic, Collet, \& Asplund}]{Chiavassa_Caldas_Selsis_Leconte_Paris_Borde_Magic_Collet_Asplund_2017}
Chiavassa, A., Caldas, A., Selsis, F., {et~al.} 2017, \bibinfo{title}{Measuring stellar granulation during planet transits,} Astronomy \& Astrophysics, 597, A94, \dodoi{10.1051/0004-6361/201528018}

\bibitem[{L.-P. {Coulombe} {et~al.}(2025){Coulombe}, {Benneke}, {Krissansen-Totton}, {L'Heureux}, {Piaulet-Ghorayeb}, {Radica}, {Roy}, {Ahrer}, {Cadieux}, {Miguel}, {Schlichting}, {Delgado-Mena}, {Monaghan}, {Adamski}, {Raul}, {Cloutier}, {Komacek}, {Taylor}, {Gapp}, {Allart}, {Bouchy}, {Canto Martins}, {Cook}, {Doyon}, {Evans-Soma}, {Larue}, {Su{\'a}rez Mascare{\~n}o}, \& {Wardenier}}]{2025AJ....170..226C}
{Coulombe}, L.-P., {Benneke}, B., {Krissansen-Totton}, J., {et~al.} 2025, \bibinfo{title}{{Possible Evidence for the Presence of Volatiles on the Warm Super-Earth TOI-270 b},} \aj, 170, 226, \dodoi{10.3847/1538-3881/adfc6a}

\bibitem[{L.-P. Coulombe {et~al.}(2025)Coulombe, Radica, Benneke, D’Aoust, Dang, Cowan, Parmentier, Albert, Lafrenière, Taylor, Roy, Pelletier, Allart, Artigau, Doyon, Jayawardhana, Johnstone, Kaltenegger, Langeveld, MacDonald, Rowe, \& Turner}]{Coulombe_Radica_Benneke_DAoust_Dang_Cowan_Parmentier_Albert_Lafreniere_Taylor_etal._2025}
Coulombe, L.-P., Radica, M., Benneke, B., {et~al.} 2025, \bibinfo{title}{Highly reflective white clouds on the western dayside of an exo-Neptune,} Nature Astronomy, 9, 512–525, \dodoi{10.1038/s41550-025-02488-9}

\bibitem[{F. Dai {\&} J.~N. Winn(2017)Dai \& Winn}]{Dai_Winn_2017}
Dai, F., \& Winn, J.~N. 2017, \bibinfo{title}{The Oblique Orbit of WASP-107b from K2 Photometry,} The Astronomical Journal, 153, 205, \dodoi{10.3847/1538-3881/aa65d1}

\bibitem[{D. Deming {\&} L. Kreidberg(2026)Deming \& Kreidberg}]{Deming_Kreidberg_2026}
Deming, D., \& Kreidberg, L. 2026, \bibinfo{title}{The Secondary Eclipse of the Inflated Super-Neptune WASP-107b,} Research Notes of the AAS, 10, 99, \dodoi{10.3847/2515-5172/ae6661}

\bibitem[{G. Dransfield {et~al.}(2026)Dransfield, Petit, Triaud, Guillot, Schmider, Abe, Agabi, Barkaoui, Baycroft, Bendjoya, Brahm, Collins, Edwards, Evans, Freckelton, Grieves, Howell, Mallia, Mekarnia, Psaridi, Sebastian, Stassun, Stockdale, Stokholm, Suarez, Tan, Timmermans, Watkins, Ziegler, Soubkiou, Bouchy, Cointepas, Deloupy, Günther, Gillon, Isopi, Jehin, Jenkins, Jordán, Nielsen, Seager, Shporer, Seidel, Steiner, Trifonov, Twicken, Winn, \& Zapparata}]{Dransfield_Petit_Triaud_Guillot_Schmider_Abe_Agabi_Barkaoui_Baycroft_Bendjoya_etal._2026}
Dransfield, G., Petit, A.~C., Triaud, A. H. M.~J., {et~al.} 2026, \bibinfo{title}{ASTEP confirmation of a pair of long-period Jupiter-sized planets with extremely low densities transiting TOI-791,} Monthly Notices of the Royal Astronomical Society, 549, stag864, \dodoi{10.1093/mnras/stag864}

\bibitem[{A. Dyrek {et~al.}(2024)Dyrek, Min, Decin, Bouwman, Crouzet, Mollière, Lagage, Konings, Tremblin, Güdel, Pye, Waters, Henning, Vandenbussche, Martinez, Argyriou, Ducrot, Heinke, Looveren, Absil, Barrado, Baudoz, Boccaletti, Cossou, Coulais, Edwards, Gastaud, Glasse, Glauser, Greene, Kendrew, Krause, Lahuis, Mueller, Olofsson, Patapis, Rouan, Royer, Scheithauer, Waldmann, Whiteford, Colina, Dishoeck, Greve, Ostlin, Ray, \& Wright}]{Dyrek_Min_Decin_Bouwman_Crouzet_Molliere_Lagage_Konings_Tremblin_Gudel_etal._2024}
Dyrek, A., Min, M., Decin, L., {et~al.} 2024, \bibinfo{title}{SO$_2$, silicate clouds, but no CH$_4$ detected in a warm Neptune,} Nature, 625, 51–54, \dodoi{10.1038/s41586-023-06849-0}

\bibitem[{Q. Fan {\&} S.-F. Liu(2026)Fan \& Liu}]{Fan_Liu_2026}
Fan, Q., \& Liu, S.-F. 2026, \bibinfo{title}{Where Do Hot Jupiters Come from? Revisiting Tidal Disruption and Ejection in High-eccentricity Migration,} The Astrophysical Journal Letters, 1003, L7, \dodoi{10.3847/2041-8213/ae6659}

\bibitem[{A.~D. {Feinstein} {et~al.}(2023){Feinstein}, {Radica}, {Welbanks}, {Murray}, {Ohno}, {Coulombe}, {Espinoza}, {Bean}, {Teske}, {Benneke}, {Line}, {Rustamkulov}, {Saba}, {Tsiaras}, {Barstow}, {Fortney}, {Gao}, {Knutson}, {MacDonald}, {Mikal-Evans}, {Rackham}, {Taylor}, {Parmentier}, {Batalha}, {Berta-Thompson}, {Carter}, {Changeat}, {dos Santos}, {Gibson}, {Goyal}, {Kreidberg}, {L{\'o}pez-Morales}, {Lothringer}, {Miguel}, {Molaverdikhani}, {Moran}, {Morello}, {Mukherjee}, {Sing}, {Stevenson}, {Wakeford}, {Ahrer}, {Alam}, {Alderson}, {Allen}, {Batalha}, {Bell}, {Blecic}, {Brande}, {Caceres}, {Casewell}, {Chubb}, {Crossfield}, {Crouzet}, {Cubillos}, {Decin}, {D{\'e}sert}, {Harrington}, {Heng}, {Henning}, {Iro}, {Kempton}, {Kendrew}, {Kirk}, {Krick}, {Lagage}, {Lendl}, {Mancini}, {Mansfield}, {May}, {Mayne}, {Nikolov}, {Palle}, {Petit dit de la Roche}, {Piaulet}, {Powell}, {Redfield}, {Rogers}, {Roman}, {Roy}, {Nixon}, {Schlawin}, {Tan}, {Tremblin}, {Turner}, {Venot}, {Waalkes}, {Wheatley}, \&
  {Zhang}}]{2023Natur.614..670F}
{Feinstein}, A.~D., {Radica}, M., {Welbanks}, L., {et~al.} 2023, \bibinfo{title}{{Early Release Science of the exoplanet WASP-39b with JWST NIRISS},} \nat, 614, 670, \dodoi{10.1038/s41586-022-05674-1}

\bibitem[{D. Foreman-Mackey {et~al.}(2017)Foreman-Mackey, Agol, Ambikasaran, \& Angus}]{Foreman_Mackey_2017}
Foreman-Mackey, D., Agol, E., Ambikasaran, S., \& Angus, R. 2017, \bibinfo{title}{Fast and Scalable Gaussian Process Modeling with Applications to Astronomical Time Series,} The Astronomical Journal, 154, 220, \dodoi{10.3847/1538-3881/aa9332}

\bibitem[{D. {Foreman-Mackey} {et~al.}(2013){Foreman-Mackey}, {Hogg}, {Lang}, \& {Goodman}}]{2013PASP..125..306F}
{Foreman-Mackey}, D., {Hogg}, D.~W., {Lang}, D., \& {Goodman}, J. 2013, \bibinfo{title}{{emcee: The MCMC Hammer},} \pasp, 125, 306, \dodoi{10.1086/670067}

\bibitem[{D. {Foreman-Mackey} {et~al.}(2021){Foreman-Mackey}, {Luger}, {Agol}, {Barclay}, {Bouma}, {Brandt}, {Czekala}, {David}, {Dong}, {Gilbert}, {Gordon}, {Hedges}, {Hey}, {Morris}, {Price-Whelan}, \& {Savel}}]{Exoplanet_Joss}
{Foreman-Mackey}, D., {Luger}, R., {Agol}, E., {et~al.} 2021, \bibinfo{title}{{exoplanet: Gradient-based probabilistic inference for exoplanet data \& other astronomical time series},} arXiv e-prints, arXiv:2105.01994.
\newblock \doarXiv{2105.01994}

\bibitem[{J.~J. {Fortney} {et~al.}(2007){Fortney}, {Marley}, \& {Barnes}}]{2007ApJ...659.1661F}
{Fortney}, J.~J., {Marley}, M.~S., \& {Barnes}, J.~W. 2007, \bibinfo{title}{{Planetary Radii across Five Orders of Magnitude in Mass and Stellar Insolation: Application to Transits},} \apj, 659, 1661, \dodoi{10.1086/512120}

\bibitem[{J.~J. {Fortney} {et~al.}(2020){Fortney}, {Visscher}, {Marley}, {Hood}, {Line}, {Thorngren}, {Freedman}, \& {Lupu}}]{FortneyCH4}
{Fortney}, J.~J., {Visscher}, C., {Marley}, M.~S., {et~al.} 2020, \bibinfo{title}{{Beyond Equilibrium Temperature: How the Atmosphere/Interior Connection Affects the Onset of Methane, Ammonia, and Clouds in Warm Transiting Giant Planets},} \aj, 160, 288, \dodoi{10.3847/1538-3881/abc5bd}

\bibitem[{J. Fuller {et~al.}(2016)Fuller, Luan, \& Quataert}]{Fuller_Luan_Quataert_2016}
Fuller, J., Luan, J., \& Quataert, E. 2016, \bibinfo{title}{Resonance locking as the source of rapid tidal migration in the Jupiter and Saturn moon systems,} Monthly Notices of the Royal Astronomical Society, 458, 3867–3879, \dodoi{10.1093/mnras/stw609}

\bibitem[{P. Gao {\&} X. Zhang(2020)Gao \& Zhang}]{Gao_Zhang_2020}
Gao, P., \& Zhang, X. 2020, \bibinfo{title}{Deflating Super-puffs: Impact of Photochemical Hazes on the Observed Mass–Radius Relationship of Low-mass Planets,} The Astrophysical Journal, 890, 93, \dodoi{10.3847/1538-4357/ab6a9b}

\bibitem[{H. Glanz {et~al.}(2022)Glanz, Rozner, Perets, \& Grishin}]{Glanz_Rozner_Perets_Grishin_2022}
Glanz, H., Rozner, M., Perets, H.~B., \& Grishin, E. 2022, \bibinfo{title}{Inflated Eccentric Migration of Evolving Gas Giants II – Numerical Methodology and Basic Concepts,} The Astrophysical Journal, 931, 11, \dodoi{10.3847/1538-4357/ac6807}

\bibitem[{P. {Goldreich} {\&} S. {Soter}(1966){Goldreich} \& {Soter}}]{1966Icar....5..375G}
{Goldreich}, P., \& {Soter}, S. 1966, \bibinfo{title}{{Q in the Solar System},} \icarus, 5, 375, \dodoi{10.1016/0019-1035(66)90051-0}

\bibitem[{T. Guillot {\&} A.~P. Showman(2002)Guillot \& Showman}]{Guillot_Showman_2002}
Guillot, T., \& Showman, A.~P. 2002, \bibinfo{title}{Evolution of “51 Pegasus b-like” planets,} Astronomy \& Astrophysics, 385, 156–165, \dodoi{10.1051/0004-6361:20011624}

\bibitem[{C.~R. Harris {et~al.}(2020)Harris, Millman, van~der Walt, Gommers, Virtanen, Cournapeau, Wieser, Taylor, Berg, Smith, Kern, Picus, Hoyer, van Kerkwijk, Brett, Haldane, del R{\'{i}}o, Wiebe, Peterson, G{\'{e}}rard-Marchant, Sheppard, Reddy, Weckesser, Abbasi, Gohlke, \& Oliphant}]{harris2020array_numpy}
Harris, C.~R., Millman, K.~J., van~der Walt, S.~J., {et~al.} 2020, \bibinfo{title}{Array programming with {NumPy},} Nature, 585, 357, \dodoi{10.1038/s41586-020-2649-2}

\bibitem[{J.~D. {Hartman} {et~al.}(2011){Hartman}, {Bakos}, {Sato}, {Torres}, {Noyes}, {Latham}, {Kov{\'a}cs}, {Fischer}, {Howard}, {Johnson}, {Marcy}, {Buchhave}, {F{\"u}resz}, {Perumpilly}, {B{\'e}ky}, {Stefanik}, {Sasselov}, {Esquerdo}, {Everett}, {Csubry}, {L{\'a}z{\'a}r}, {Papp}, \& {S{\'a}ri}}]{2011ApJ...726...52H}
{Hartman}, J.~D., {Bakos}, G.~{\'A}., {Sato}, B., {et~al.} 2011, \bibinfo{title}{{HAT-P-18b and HAT-P-19b: Two Low-density Saturn-mass Planets Transiting Metal-rich K Stars},} \apj, 726, 52, \dodoi{10.1088/0004-637X/726/1/52}

\bibitem[{G.~W. Henry {et~al.}(1999)Henry, Marcy, Butler, \& Vogt}]{Henry_Marcy_Butler_Vogt_1999}
Henry, G.~W., Marcy, G.~W., Butler, R.~P., \& Vogt, S.~S. 1999, \bibinfo{title}{A Transiting “51 Peg-like”Planet*,} The Astrophysical Journal, 529, L41, \dodoi{10.1086/312458}

\bibitem[{M.~D. Hoffman {\&} A. Gelman(2014)Hoffman \& Gelman}]{NUTS_Hoffman}
Hoffman, M.~D., \& Gelman, A. 2014, \bibinfo{title}{The No-U-turn sampler: adaptively setting path lengths in Hamiltonian Monte Carlo,} J. Mach. Learn. Res., 15, 1593–1623

\bibitem[{J.~D. Hunter(2007)Hunter}]{matplotlib}
Hunter, J.~D. 2007, \bibinfo{title}{Matplotlib: A 2D graphics environment,} Computing in Science \& Engineering, 9, 90, \dodoi{10.1109/MCSE.2007.55}

\bibitem[{P. {Hut}(1981){Hut}}]{Hut_1981}
{Hut}, P. 1981, \bibinfo{title}{{Tidal evolution in close binary systems.},} \aap, 99, 126

\bibitem[{L. Ibgui {\&} A. Burrows(2009)Ibgui \& Burrows}]{Ibgui_Burrows_2009}
Ibgui, L., \& Burrows, A. 2009, \bibinfo{title}{COUPLED EVOLUTION WITH TIDES OF THE RADIUS AND ORBIT OF TRANSITING GIANT PLANETS: GENERAL RESULTS,} The Astrophysical Journal, 700, 1921, \dodoi{10.1088/0004-637X/700/2/1921}

\bibitem[{L. Ibgui {et~al.}(2011)Ibgui, Spiegel, \& Burrows}]{Ibgui_2011}
Ibgui, L., Spiegel, D.~S., \& Burrows, A. 2011, \bibinfo{title}{EXPLORATIONS INTO THE VIABILITY OF COUPLED RADIUS-ORBIT EVOLUTIONARY MODELS FOR INFLATED PLANETS,} The Astrophysical Journal, 727, 75, \dodoi{10.1088/0004-637x/727/2/75}

\bibitem[{B. {Jackson} {et~al.}(2009){Jackson}, {Barnes}, \& {Greenberg}}]{Jackson2009}
{Jackson}, B., {Barnes}, R., \& {Greenberg}, R. 2009, \bibinfo{title}{{Observational Evidence for Tidal Destruction of Exoplanets},} \apj, 698, 1357, \dodoi{10.1088/0004-637X/698/2/1357}

\bibitem[{R.~A. Jacobson {\&} R.~S. Park(2025)Jacobson \& Park}]{Jacobson_Park_2025}
Jacobson, R.~A., \& Park, R.~S. 2025, \bibinfo{title}{The Orbits of Uranus, Its Satellites and Rings, the Gravity Field of the Uranian System, and the Orientation of the Poles of Uranus and Its Satellites,} The Astronomical Journal, 169, 65, \dodoi{10.3847/1538-3881/ad99d1}

\bibitem[{P. {Jakobsen} {et~al.}(2022){Jakobsen}, {Ferruit}, {Alves de Oliveira}, {Arribas}, {Bagnasco}, {Barho}, {Beck}, {Birkmann}, {B{\"o}ker}, {Bunker}, {Charlot}, {de Jong}, {de Marchi}, {Ehrenwinkler}, {Falcolini}, {Fels}, {Franx}, {Franz}, {Funke}, {Giardino}, {Gnata}, {Holota}, {Honnen}, {Jensen}, {Jentsch}, {Johnson}, {Jollet}, {Karl}, {Kling}, {K{\"o}hler}, {Kolm}, {Kumari}, {Lander}, {Lemke}, {L{\'o}pez-Caniego}, {L{\"u}tzgendorf}, {Maiolino}, {Manjavacas}, {Marston}, {Maschmann}, {Maurer}, {Messerschmidt}, {Moseley}, {Mosner}, {Mott}, {Muzerolle}, {Pirzkal}, {Pittet}, {Plitzke}, {Posselt}, {Rapp}, {Rauscher}, {Rawle}, {Rix}, {R{\"o}del}, {Rumler}, {Sabbi}, {Salvignol}, {Schmid}, {Sirianni}, {Smith}, {Strada}, {te Plate}, {Valenti}, {Wettemann}, {Wiehe}, {Wiesmayer}, {Willott}, {Wright}, {Zeidler}, \& {Zincke}}]{2022A&A...661A..80J}
{Jakobsen}, P., {Ferruit}, P., {Alves de Oliveira}, C., {et~al.} 2022, \bibinfo{title}{{The Near-Infrared Spectrograph (NIRSpec) on the James Webb Space Telescope. I. Overview of the instrument and its capabilities},} \aap, 661, A80, \dodoi{10.1051/0004-6361/202142663}

\bibitem[{D.~A. James {\&} L. Stixrude(2024)James \& Stixrude}]{James_Stixrude_2024}
James, D.~A., \& Stixrude, L. 2024, \bibinfo{title}{Thermal and Tidal Evolution of Ice Giants with Growing Frozen Cores: The Case of Neptune,} Space Science Reviews, 220, 21, \dodoi{10.1007/s11214-024-01053-6}

\bibitem[{D.~M. {Kipping}(2013){Kipping}}]{Exoplanet_Kipping13}
{Kipping}, D.~M. 2013, \bibinfo{title}{{Efficient, uninformative sampling of limb darkening coefficients for two-parameter laws},} \mnras, 435, 2152, \dodoi{10.1093/mnras/stt1435}

\bibitem[{T.~D. {Komacek} {et~al.}(2020){Komacek}, {Thorngren}, {Lopez}, \& {Ginzburg}}]{2020ApJ...893...36K}
{Komacek}, T.~D., {Thorngren}, D.~P., {Lopez}, E.~D., \& {Ginzburg}, S. 2020, \bibinfo{title}{{Reinflation of Warm and Hot Jupiters},} \apj, 893, 36, \dodoi{10.3847/1538-4357/ab7eb4}

\bibitem[{T. Konings {et~al.}(2025)Konings, Heinke, Baeyens, Hakim, Christiaens, \& Decin}]{Konings_Heinke_Baeyens_Hakim_Christiaens_Decin_2025}
Konings, T., Heinke, L., Baeyens, R., {et~al.} 2025, \bibinfo{title}{Reliability of 1D radiative-convective photochemical-equilibrium retrievals on transit spectra of WASP-107b,} Astronomy \& Astrophysics, 701, A133, \dodoi{10.1051/0004-6361/202554885}

\bibitem[{Y. Kozai(1962)Kozai}]{Kozai_1962}
Kozai, Y. 1962, \bibinfo{title}{Secular perturbations of asteroids with high inclination and eccentricity,} The Astronomical Journal, 67, 591–598, \dodoi{10.1086/108790}

\bibitem[{L. Kreidberg {et~al.}(2018)Kreidberg, Line, Thorngren, Morley, \& Stevenson}]{Kreidberg_Line_Thorngren_Morley_Stevenson_2018}
Kreidberg, L., Line, M.~R., Thorngren, D., Morley, C.~V., \& Stevenson, K.~B. 2018, \bibinfo{title}{Water, High-altitude Condensates, and Possible Methane Depletion in the Atmosphere of the Warm Super-Neptune WASP-107b,} The Astrophysical Journal Letters, 858, L6, \dodoi{10.3847/2041-8213/aabfce}

\bibitem[{V. Krishnamurthy {et~al.}(2025)Krishnamurthy, Carteret, Piaulet-Ghorayeb, Splinter, Doshi, Radica, Coulombe, Allart, Bourrier, Cowan, Doyon, Lafrenière, Albert, Benneke, Dang, Jayawardhana, Johnstone, Kaltenegger, Langeveld, Pelletier, Rowe, Roy, Taylor, \& Turner}]{Krishnamurthy_Carteret_Piaulet-Ghorayeb_Splinter_Doshi_Radica_Coulombe_Allart_Bourrier_Cowan_etal._2025}
Krishnamurthy, V., Carteret, Y., Piaulet-Ghorayeb, C., {et~al.} 2025, \bibinfo{title}{Continuous helium absorption from both the leading and trailing tails of WASP-107 b,} Nature Astronomy, 1–13, \dodoi{10.1038/s41550-025-02710-8}

\bibitem[{V. {Lainey}(2016){Lainey}}]{2016CeMDA.126..145L}
{Lainey}, V. 2016, \bibinfo{title}{{Quantification of tidal parameters from Solar System data},} Celestial Mechanics and Dynamical Astronomy, 126, 145, \dodoi{10.1007/s10569-016-9695-y}

\bibitem[{G. Laughlin {et~al.}(2011)Laughlin, Crismani, \& Adams}]{Laughlin_Crismani_Adams_2011}
Laughlin, G., Crismani, M., \& Adams, F.~C. 2011, \bibinfo{title}{ON THE ANOMALOUS RADII OF THE TRANSITING EXTRASOLAR PLANETS,} The Astrophysical Journal Letters, 729, L7, \dodoi{10.1088/2041-8205/729/1/L7}

\bibitem[{J. {Leconte} {et~al.}(2010){Leconte}, {Chabrier}, {Baraffe}, \& {Levrard}}]{Leconte_2010}
{Leconte}, J., {Chabrier}, G., {Baraffe}, I., \& {Levrard}, B. 2010, \bibinfo{title}{{Is tidal heating sufficient to explain bloated exoplanets? Consistent calculations accounting for finite initial eccentricity},} \aap, 516, A64, \dodoi{10.1051/0004-6361/201014337}

\bibitem[{E.~J. {Lee}(2019){Lee}}]{2019ApJ...878...36L}
{Lee}, E.~J. 2019, \bibinfo{title}{{The Boundary between Gas-rich and Gas-poor Planets},} \apj, 878, 36, \dodoi{10.3847/1538-4357/ab1b40}

\bibitem[{M.~L. Lidov(1962)Lidov}]{Lidov_1962}
Lidov, M.~L. 1962, \bibinfo{title}{The evolution of orbits of artificial satellites of planets under the action of gravitational perturbations of external bodies,} Planetary and Space Science, 9, 719–759, \dodoi{10.1016/0032-0633(62)90129-0}

\bibitem[{A. Louca {et~al.}(2026)Louca, Tsai, \& Miguel}]{louca2026longtermimpactstellarmdwarf}
Louca, A., Tsai, S.-M., \& Miguel, Y. 2026, Can the Long-Term Impact of Stellar M-Dwarf Flares Alter the Spectral Features of a Giant Gaseous Exoplanet? \doarXiv{2609.09970}

\bibitem[{M.~M. Mahmud {et~al.}(2023)Mahmud, Penev, \& Schussler}]{Mahmud_Penev_Schussler_2023}
Mahmud, M.~M., Penev, K.~M., \& Schussler, J.~A. 2023, \bibinfo{title}{Measuring tidal dissipation in giant planets from tidal circularization,} Monthly Notices of the Royal Astronomical Society, 525, 876–897, \dodoi{10.1093/mnras/stad2298}

\bibitem[{M.~S. {Marley} {et~al.}(2021){Marley}, {Saumon}, {Visscher}, {Lupu}, {Freedman}, {Morley}, {Fortney}, {Seay}, {Smith}, {Teal}, \& {Wang}}]{2021ApJ...920...85M}
{Marley}, M.~S., {Saumon}, D., {Visscher}, C., {et~al.} 2021, \bibinfo{title}{{The Sonora Brown Dwarf Atmosphere and Evolution Models. I. Model Description and Application to Cloudless Atmospheres in Rainout Chemical Equilibrium},} \apj, 920, 85, \dodoi{10.3847/1538-4357/ac141d}

\bibitem[{N.~T. Marston {et~al.}(2026)Marston, Becker, \& Howe}]{marston2026superpuffsdefycoreaccretion}
Marston, N.~T., Becker, J., \& Howe, A.~R. 2026, Do Super-Puffs Defy Core Accretion? Population-Wide Interior Structure Constraints, \doarXiv{2606.11330}

\bibitem[{M. {Mayor} {\&} D. {Queloz}(1995){Mayor} \& {Queloz}}]{1995Natur.378..355M}
{Mayor}, M., \& {Queloz}, D. 1995, \bibinfo{title}{{A Jupiter-mass companion to a solar-type star},} \nat, 378, 355, \dodoi{10.1038/378355a0}

\bibitem[{N. {Miller} {et~al.}(2009){Miller}, {Fortney}, \& {Jackson}}]{MILLER2009ApJ...702.1413M}
{Miller}, N., {Fortney}, J.~J., \& {Jackson}, B. 2009, \bibinfo{title}{{Inflating and Deflating Hot Jupiters: Coupled Tidal and Thermal Evolution of Known Transiting Planets},} \apj, 702, 1413, \dodoi{10.1088/0004-637X/702/2/1413}

\bibitem[{S. Millholland(2019)Millholland}]{Millholland_2019}
Millholland, S. 2019, \bibinfo{title}{Tidally Induced Radius Inflation of Sub-Neptunes,} The Astrophysical Journal, 886, 72, \dodoi{10.3847/1538-4357/ab4c3f}

\bibitem[{S. {Millholland} {\&} G. {Laughlin}(2019){Millholland} \& {Laughlin}}]{2019NatAs...3..424M}
{Millholland}, S., \& {Laughlin}, G. 2019, \bibinfo{title}{{Obliquity-driven sculpting of exoplanetary systems},} Nature Astronomy, 3, 424, \dodoi{10.1038/s41550-019-0701-7}

\bibitem[{S. {Millholland} {et~al.}(2020){Millholland}, {Petigura}, \& {Batygin}}]{Millholland2020}
{Millholland}, S., {Petigura}, E., \& {Batygin}, K. 2020, \bibinfo{title}{{Tidal Inflation Reconciles Low-density Sub-Saturns with Core Accretion},} \apj, 897, 7, \dodoi{10.3847/1538-4357/ab959c}

\bibitem[{W. Misener {et~al.}(2025)Misener, Schulik, Schlichting, \& Owen}]{Misener_Schulik_Schlichting_Owen_2025}
Misener, W., Schulik, M., Schlichting, H.~E., \& Owen, J.~E. 2025, \bibinfo{title}{Blowin’ in the Nonisothermal Wind: Core-powered Mass Loss with Hydrodynamic Radiative Transfer,} The Astrophysical Journal, 980, 152, \dodoi{10.3847/1538-4357/ada777}

\bibitem[{W. Misener {et~al.}(2026)Misener, Schulik, Schlichting, \& Owen}]{Misener_Schulik_Schlichting_Owen_2026}
Misener, W., Schulik, M., Schlichting, H.~E., \& Owen, J.~E. 2026, \bibinfo{title}{Characterizing the bolometric-photoevaporative transition in young sub-Neptunes with radiation-hydrodynamic simulations,} \dodoi{10.48550/arXiv.2605.02766}

\bibitem[{C. {Mordasini} {et~al.}(2008){Mordasini}, {Alibert}, {Benz}, \& {Naef}}]{2008ASPC..398..235M}
{Mordasini}, C., {Alibert}, Y., {Benz}, W., \& {Naef}, D. 2008, \bibinfo{title}{{Giant Planet Formation by Core Accretion},} in Astronomical Society of the Pacific Conference Series, Vol. 398, Extreme Solar Systems, ed. D.~{Fischer}, F.~A. {Rasio}, S.~E. {Thorsett}, \& A.~{Wolszczan}, 235, \dodoi{10.48550/arXiv.0710.5667}

\bibitem[{T. Močnik {et~al.}(2017)Močnik, Hellier, Anderson, Clark, \& Southworth}]{Mo_nik_2017}
Močnik, T., Hellier, C., Anderson, D.~R., Clark, B. J.~M., \& Southworth, J. 2017, \bibinfo{title}{Starspots on WASP-107 and pulsations of WASP-118,} Monthly Notices of the Royal Astronomical Society, 469, 1622–1629, \dodoi{10.1093/mnras/stx972}

\bibitem[{M.~M. Murphy {et~al.}(2024)Murphy, Beatty, Schlawin, Bell, Line, Greene, Parmentier, Rauscher, Welbanks, Fortney, \& Rieke}]{Murphy_Beatty_Schlawin_Bell_Line_Greene_Parmentier_Rauscher_Welbanks_Fortney_etal._2024}
Murphy, M.~M., Beatty, T.~G., Schlawin, E., {et~al.} 2024, \bibinfo{title}{Evidence for Morning-to-Evening Limb Asymmetry on the Cool Low-Density Exoplanet WASP-107b,} Nature Astronomy, 8, 1562–1574, \dodoi{10.1038/s41550-024-02367-9}

\bibitem[{M.~M. Murphy {et~al.}(2025)Murphy, Beatty, Schlawin, Bell, Radica, Kennedy, Mehta, Welbanks, Line, Parmentier, Greene, Mukherjee, Fortney, Ohno, Wiser, Arnold, Rauscher, Edelman, \& Rieke}]{Murphy_Beatty_Schlawin_Bell_Radica_Kennedy_Mehta_Welbanks_Line_Parmentier_etal._2025}
Murphy, M.~M., Beatty, T.~G., Schlawin, E., {et~al.} 2025, \bibinfo{title}{A Panchromatic Characterization of the Evening and Morning Atmosphere of WASP-107 b: Composition and Cloud Variations, and Insight into the Effect of Stellar Contamination,} \dodoi{10.48550/arXiv.2505.13602}

\bibitem[{L. Naponiello {et~al.}(2025)Naponiello, Bonomo, Mancini, Steinmeyer, Biazzo, Polychroni, Dorn, Turrini, Lanza, Sozzetti, Desidera, Damasso, Collins, Carleo, Collins, Colombo, D’Arpa, Dumusque, González, Guilluy, Lorenzi, Mantovan, Nardiello, Pinamonti, Schwarz, Singh, Watkins, \& Zingales}]{Naponiello_Bonomo_Mancini_Steinmeyer_Biazzo_Polychroni_Dorn_Turrini_Lanza_Sozzetti_etal._2025}
Naponiello, L., Bonomo, A.~S., Mancini, L., {et~al.} 2025, \bibinfo{title}{The GAPS programme at TNG - LXIV. An inner eccentric sub-Neptune and an outer sub-Neptune-mass candidate around BD+00 444 (TOI-2443),} Astronomy \& Astrophysics, 693, A7, \dodoi{10.1051/0004-6361/202451859}

\bibitem[{N. Nikolov {\&} F. Sainsbury-Martinez(2015)Nikolov \& Sainsbury-Martinez}]{Nikolov_Sainsbury-Martinez_2015}
Nikolov, N., \& Sainsbury-Martinez, F. 2015, \bibinfo{title}{RADIAL VELOCITY ECLIPSE MAPPING OF EXOPLANETS,} The Astrophysical Journal, 808, 57, \dodoi{10.1088/0004-637X/808/1/57}

\bibitem[{F. Nimmo(2023)Nimmo}]{Nimmo_2023}
Nimmo, F. 2023, \bibinfo{title}{Strong Tidal Dissipation at Uranus?} The Planetary Science Journal, 4, 241, \dodoi{10.3847/PSJ/ad0cfb}

\bibitem[{K.~I. {{\"O}berg} {et~al.}(2011){{\"O}berg}, {Murray-Clay}, \& {Bergin}}]{2011ApJ...743L..16O}
{{\"O}berg}, K.~I., {Murray-Clay}, R., \& {Bergin}, E.~A. 2011, \bibinfo{title}{{The Effects of Snowlines on C/O in Planetary Atmospheres},} \apjl, 743, L16, \dodoi{10.1088/2041-8205/743/1/L16}

\bibitem[{K. Ohno {\&} J.~J. Fortney(2022)Ohno \& Fortney}]{Ohno_Fortney_2022}
Ohno, K., \& Fortney, J.~J. 2022, \bibinfo{title}{A Framework for Characterizing Transmission Spectra of Exoplanets with Circumplanetary Rings,} The Astrophysical Journal, 930, 50, \dodoi{10.3847/1538-4357/ac6029}

\bibitem[{K. Ohno {\&} Y.~A. Tanaka(2021)Ohno \& Tanaka}]{Ohno_Tanaka_2021}
Ohno, K., \& Tanaka, Y.~A. 2021, \bibinfo{title}{Grain Growth in Escaping Atmospheres: Implications for the Radius Inflation of Super-Puffs,} The Astrophysical Journal, 920, 124, \dodoi{10.3847/1538-4357/ac1516}

\bibitem[{J.~E. Owen {\&} H.~E. Schlichting(2024)Owen \& Schlichting}]{Owen_Schlichting_2024}
Owen, J.~E., \& Schlichting, H.~E. 2024, \bibinfo{title}{Mapping out the parameter space for photoevaporation and core-powered mass-loss,} Monthly Notices of the Royal Astronomical Society, 528, 1615–1629, \dodoi{10.1093/mnras/stad3972}

\bibitem[{V. Parmentier {et~al.}(2026)Parmentier, Stevenson, Welbanks, Taylor, Schlawin, Coulombe, Tang, Line, Shivkumar, Tan, Bean, Désert, Fortney, Gao, Hammond, Kempton, Komacek, \& Weiner~Mansfield}]{Parmentier_2026}
Parmentier, V., Stevenson, K.~B., Welbanks, L., {et~al.} 2026, \bibinfo{title}{Horizontal transport as a source of disequilibrium chemistry on the nightside of a hot exoplanet,} Nature Astronomy, 10, 1011–1019, \dodoi{10.1038/s41550-026-02845-2}

\bibitem[{F. Pereira {et~al.}(2019)Pereira, Campante, Cunha, Faria, Santos, Barros, Demangeon, Kuszlewicz, \& Corsaro}]{Pereira_Campante_Cunha_Faria_Santos_Barros_Demangeon_Kuszlewicz_Corsaro_2019}
Pereira, F., Campante, T.~L., Cunha, M.~S., {et~al.} 2019, \bibinfo{title}{Gaussian process modelling of granulation and oscillations in red giant stars,} Monthly Notices of the Royal Astronomical Society, 489, 5764–5774, \dodoi{10.1093/mnras/stz2405}

\bibitem[{M.~W. {Phillips} {et~al.}(2020){Phillips}, {Tremblin}, {Baraffe}, {Chabrier}, {Allard}, {Spiegelman}, {Goyal}, {Drummond}, \& {H{\'e}brard}}]{2020A&A...637A..38P}
{Phillips}, M.~W., {Tremblin}, P., {Baraffe}, I., {et~al.} 2020, \bibinfo{title}{{A new set of atmosphere and evolution models for cool T-Y brown dwarfs and giant exoplanets},} \aap, 637, A38, \dodoi{10.1051/0004-6361/201937381}

\bibitem[{C. Piaulet {et~al.}(2021)Piaulet, Benneke, Rubenzahl, Howard, Lee, Thorngren, Angus, Peterson, Schlieder, Werner, Kreidberg, Jaouni, Crossfield, Ciardi, Petigura, Livingston, Dressing, Fulton, Beichman, Christiansen, Gorjian, Hardegree-Ullman, Krick, \& Sinukoff}]{Piaulet_Benneke_Rubenzahl_Howard_Lee_Thorngren_Angus_Peterson_Schlieder_Werner_etal._2021}
Piaulet, C., Benneke, B., Rubenzahl, R.~A., {et~al.} 2021, \bibinfo{title}{WASP-107b’s density is even lower: a case study for the physics of planetary gas envelope accretion and orbital migration,} The Astronomical Journal, 161, 70, \dodoi{10.3847/1538-3881/abcd3c}

\bibitem[{A.~L. Piro {\&} S. Vissapragada(2020)Piro \& Vissapragada}]{Piro_Vissapragada_2020}
Piro, A.~L., \& Vissapragada, S. 2020, \bibinfo{title}{Exploring Whether Super-puffs can be Explained as Ringed Exoplanets,} The Astronomical Journal, 159, 131, \dodoi{10.3847/1538-3881/ab7192}

\bibitem[{A.~S. {Polanski} {et~al.}(2024){Polanski}, {Lubin}, {Beard}, {Akana Murphy}, {Rubenzahl}, {Hill}, {Crossfield}, {Chontos}, {Robertson}, {Isaacson}, {Kane}, {Ciardi}, {Batalha}, {Dressing}, {Fulton}, {Howard}, {Huber}, {Petigura}, {Weiss}, {Angelo}, {Behmard}, {Blunt}, {Brinkman}, {Dai}, {Dalba}, {Fetherolf}, {Giacalone}, {Hirsch}, {Holcomb}, {Kosiarek}, {Mayo}, {MacDougall}, {Mo{\v{c}}nik}, {Pidhorodetska}, {Rice}, {Rosenthal}, {Scarsdale}, {Turtelboom}, {Tyler}, {Van Zandt}, {Yee}, {Coria}, {Dulz}, {Hartman}, {Householder}, {Lange}, {Langford}, {Louden}, {Siegel}, {Gilbert}, {Gonzales}, {Schlieder}, {Boyle}, {Christiansen}, {Clark}, {Fernandes}, {Lund}, {Savel}, {Gill}, {Beichman}, {Matson}, {Matthews}, {Furlan}, {Howell}, {Scott}, {Everett}, {Livingston}, {Ershova}, {Cheryasov}, {Safonov}, {Lillo-Box}, {Barrado}, \& {Morales-Calder{\'o}n}}]{2024ApJS..272...32P}
{Polanski}, A.~S., {Lubin}, J., {Beard}, C., {et~al.} 2024, \bibinfo{title}{{The TESS-Keck Survey. XX. 15 New TESS Planets and a Uniform RV Analysis of All Survey Targets},} \apjs, 272, 32, \dodoi{10.3847/1538-4365/ad4484}

\bibitem[{J.~B. {Pollack} {et~al.}(1996){Pollack}, {Hubickyj}, {Bodenheimer}, {Lissauer}, {Podolak}, \& {Greenzweig}}]{1996Icar..124...62P}
{Pollack}, J.~B., {Hubickyj}, O., {Bodenheimer}, P., {et~al.} 1996, \bibinfo{title}{{Formation of the Giant Planets by Concurrent Accretion of Solids and Gas},} \icarus, 124, 62, \dodoi{10.1006/icar.1996.0190}

\bibitem[{M. Poon {et~al.}(2024)Poon, Bryan, Rein, Morley, Mace, Zhou, \& Bowler}]{Poon_Bryan_Rein_Morley_Mace_Zhou_Bowler_2024}
Poon, M., Bryan, M.~L., Rein, H., {et~al.} 2024, \bibinfo{title}{Leaning Sideways: VHS 1256-1257 b is a Super-Jupiter with a Uranus-like Obliquity,} The Astronomical Journal, 168, 270, \dodoi{10.3847/1538-3881/ad84e5}

\bibitem[{S.~N. Quinn {et~al.}(2014)Quinn, White, Latham, Buchhave, Torres, Stefanik, Berlind, Bieryla, Calkins, Esquerdo, Fűrész, Geary, \& Szentgyorgyi}]{Quinn_White_Latham_Buchhave_Torres_Stefanik_Berlind_Bieryla_Calkins_Esquerdo_etal._2014}
Quinn, S.~N., White, R.~J., Latham, D.~W., {et~al.} 2014, \bibinfo{title}{HD 285507b: An Eccentric Hot Jupiter in the Hyades Open Cluster,} The Astrophysical Journal, 787, 27, \dodoi{10.1088/0004-637X/787/1/27}

\bibitem[{M. {Radica}(2024){Radica}}]{2024JOSS....9.6898R}
{Radica}, M. 2024, \bibinfo{title}{{exoTEDRF: An EXOplanet Transit and Eclipse Data Reduction Framework},} The Journal of Open Source Software, 9, 6898, \dodoi{10.21105/joss.06898}

\bibitem[{M. {Radica} {et~al.}(2023){Radica}, {Welbanks}, {Espinoza}, {Taylor}, {Coulombe}, {Feinstein}, {Goyal}, {Scarsdale}, {Albert}, {Baghel}, {Bean}, {Blecic}, {Lafreni{\`e}re}, {MacDonald}, {Zamyatina}, {Allart1}, {Artigau}, {Batalha}, {Cook}, {Cowan}, {Dang}, {Doyon}, {Fournier-Tondreau}, {Johnstone}, {Line}, {Moran}, {Mukherjee}, {Pelletier}, {Roy}, {Talens}, {Filippazzo}, {Pontoppidan}, \& {Volk}}]{2023MNRAS.524..835R}
{Radica}, M., {Welbanks}, L., {Espinoza}, N., {et~al.} 2023, \bibinfo{title}{{Awesome SOSS: transmission spectroscopy of WASP-96b with NIRISS/SOSS},} \mnras, 524, 835, \dodoi{10.1093/mnras/stad1762}

\bibitem[{E. Rauscher(2017)Rauscher}]{Rauscher_2017}
Rauscher, E. 2017, \bibinfo{title}{Models of Warm Jupiter Atmospheres: Observable Signatures of Obliquity,} The Astrophysical Journal, 846, 69, \dodoi{10.3847/1538-4357/aa81c3}

\bibitem[{J.~G. Rogers {et~al.}(2021)Rogers, Gupta, Owen, \& Schlichting}]{Rogers_Gupta_Owen_Schlichting_2021}
Rogers, J.~G., Gupta, A., Owen, J.~E., \& Schlichting, H.~E. 2021, \bibinfo{title}{Photoevaporation versus core-powered mass-loss: model comparison with the 3D radius gap,} Monthly Notices of the Royal Astronomical Society, 508, 5886–5902, \dodoi{10.1093/mnras/stab2897}

\bibitem[{R. {Rubenzahl} {et~al.}(2023){Rubenzahl}, {Dai}, \& {Howard}}]{2023AAS...24132301R}
{Rubenzahl}, R., {Dai}, F., \& {Howard}, A. 2023, \bibinfo{title}{{Squad up: WASP-107 b joins an emerging population of hot polar Neptunes around cool stars},} in American Astronomical Society Meeting Abstracts, Vol. 241, American Astronomical Society Meeting Abstracts \#241, 323.01

\bibitem[{R.~A. Rubenzahl {et~al.}(2021)Rubenzahl, Dai, Howard, Chontos, Giacalone, Lubin, Rosenthal, Isaacson, Batalha, Crossfield, Dressing, Fulton, Huber, Kane, Petigura, Robertson, Roy, Weiss, Beard, Hill, Mayo, Močnik, Murphy, \& Scarsdale}]{Rubenzahl_Dai_Howard_Chontos_Giacalone_Lubin_Rosenthal_Isaacson_Batalha_Crossfield_etal._2021}
Rubenzahl, R.~A., Dai, F., Howard, A.~W., {et~al.} 2021, \bibinfo{title}{The TESS-Keck Survey IV: A Retrograde, Polar Orbit for the Ultra-Low-Density, Hot Super-Neptune WASP-107b,} The Astronomical Journal, 161, 119, \dodoi{10.3847/1538-3881/abd177}

\bibitem[{F. {Sainsbury-Martinez} {et~al.}(2019){Sainsbury-Martinez}, {Wang}, {Fromang}, {Tremblin}, {Dubos}, {Meurdesoif}, {Spiga}, {Leconte}, {Baraffe}, {Chabrier}, {Mayne}, {Drummond}, \& {Debras}}]{2019A&A...632A.114S}
{Sainsbury-Martinez}, F., {Wang}, P., {Fromang}, S., {et~al.} 2019, \bibinfo{title}{{Idealised simulations of the deep atmosphere of hot Jupiters. Deep, hot adiabats as a robust solution to the radius inflation problem},} \aap, 632, A114, \dodoi{10.1051/0004-6361/201936445}

\bibitem[{S. Sarkar {et~al.}(2018)Sarkar, Argyriou, Vandenbussche, Papageorgiou, \& Pascale}]{Sarkar_Argyriou_Vandenbussche_Papageorgiou_Pascale_2018}
Sarkar, S., Argyriou, I., Vandenbussche, B., Papageorgiou, A., \& Pascale, E. 2018, \bibinfo{title}{Stellar pulsation and granulation as noise sources in exoplanet transit spectroscopy in the ARIEL space mission,} Monthly Notices of the Royal Astronomical Society, 481, 2871–2877, \dodoi{10.1093/mnras/sty2453}

\bibitem[{S.~P. Schmidt {et~al.}(2026)Schmidt, Thorngren, \& Schlaufman}]{Schmidt_Thorngren_Schlaufman_2026}
Schmidt, S.~P., Thorngren, D.~P., \& Schlaufman, K.~C. 2026, \bibinfo{title}{Hot Jupiters Are Inflated Primarily by Shallow Heating,} The Astrophysical Journal, 1001, 35, \dodoi{10.3847/1538-4357/ae4c5e}

\bibitem[{A.~D. Schneider {et~al.}(2022)Schneider, Carone, Decin, Jørgensen, \& Helling}]{Schneider_Carone_Decin_Jorgensen_Helling_2022}
Schneider, A.~D., Carone, L., Decin, L., Jørgensen, U.~G., \& Helling, C. 2022, \bibinfo{title}{No evidence for radius inflation in hot Jupiters from vertical advection of heat,} Astronomy \& Astrophysics, 666, L11, \dodoi{10.1051/0004-6361/202244797}

\bibitem[{R. Sethi {\&} S. Millholland(2025)Sethi \& Millholland}]{Sethi_Millholland_2025}
Sethi, R., \& Millholland, S. 2025, \bibinfo{title}{Tidal Inflation is Stronger for Misaligned Neptune-Sized Planets Than Aligned Ones,} \dodoi{10.48550/arXiv.2506.24100}

\bibitem[{I.~I. Shevchenko(2017)Shevchenko}]{Shevchenko_2017}
Shevchenko, I.~I. 2017, Astrophysics and Space Science Library, Vol. 441, The Lidov-Kozai Effect - Applications in Exoplanet Research and Dynamical Astronomy (Cham: Springer International Publishing), \dodoi{10.1007/978-3-319-43522-0}

\bibitem[{D.~K. Sing {et~al.}(2024)Sing, Rustamkulov, Thorngren, Barstow, Tremblin, Oliveira, Beck, Birkmann, Challener, Crouzet, Espinoza, Ferruit, Giardino, Gressier, Lee, Lewis, Maiolino, Manjavacas, Rauscher, Sirianni, \& Valenti}]{Sing_Rustamkulov_Thorngren_Barstow_Tremblin_Oliveira_Beck_Birkmann_Challener_Crouzet_etal._2024}
Sing, D.~K., Rustamkulov, Z., Thorngren, D.~P., {et~al.} 2024, \bibinfo{title}{A warm Neptune’s methane reveals core mass and vigorous atmospheric mixing,} Nature, 630, 831–835, \dodoi{10.1038/s41586-024-07395-z}

\bibitem[{J.~J. Spake {et~al.}(2021)Spake, Oklopčić, \& Hillenbrand}]{Spake_Oklopcic_Hillenbrand_2021}
Spake, J.~J., Oklopčić, A., \& Hillenbrand, L.~A. 2021, \bibinfo{title}{The Posttransit Tail of WASP-107b Observed at 10830 Å,} The Astronomical Journal, 162, 284, \dodoi{10.3847/1538-3881/ac178a}

\bibitem[{J.~J. Spake {et~al.}(2018)Spake, Sing, Evans, Oklopčić, Bourrier, Kreidberg, Rackham, Irwin, Ehrenreich, Wyttenbach, Wakeford, Zhou, Chubb, Nikolov, Goyal, Henry, Williamson, Blumenthal, Anderson, Hellier, Charbonneau, Udry, \& Madhusudhan}]{Spake_Sing_Evans_Oklopcic_Bourrier_Kreidberg_Rackham_Irwin_Ehrenreich_Wyttenbach_etal._2018}
Spake, J.~J., Sing, D.~K., Evans, T.~M., {et~al.} 2018, \bibinfo{title}{Helium in the eroding atmosphere of an exoplanet,} Nature, 557, 68–70, \dodoi{10.1038/s41586-018-0067-5}

\bibitem[{S.~K. Suar {\&} S.~C. Millholland(2025)Suar \& Millholland}]{Suar_Millholland_2025}
Suar, S.~K., \& Millholland, S.~C. 2025, \bibinfo{title}{Planetary Obliquity Excitation through Pre-main-sequence Stellar Evolution,} The Astrophysical Journal, 989, 111, \dodoi{10.3847/1538-4357/ade686}

\bibitem[{Q. Sun {et~al.}(2022)Sun, Xuesong~Wang, Gan, \& Mann}]{Sun_XuesongWang_Gan_Mann_2022}
Sun, Q., Xuesong~Wang, S., Gan, T., \& Mann, A.~W. 2022, \bibinfo{title}{A Search for Exoplanets in Open Clusters and Young Associations based on TESS Objects of Interest,} Research in Astronomy and Astrophysics, 22, 075008, \dodoi{10.1088/1674-4527/ac6fb9}

\bibitem[{Y. Tang {et~al.}(2025)Tang, Fortney, Murray-Clay, \& Broome}]{Tang_Fortney_Murray-Clay_Broome_2025}
Tang, Y., Fortney, J.~J., Murray-Clay, R., \& Broome, M. 2025, \bibinfo{title}{Understanding the Origins of Super-puff Planets: A New Mass-loss Regime Coupled to Planetary Evolution,} The Astrophysical Journal, 995, 20, \dodoi{10.3847/1538-4357/ae147a}

\bibitem[{D. Thorngren {et~al.}(2019)Thorngren, Gao, \& Fortney}]{Thorngren_Gao_Fortney_2019}
Thorngren, D., Gao, P., \& Fortney, J.~J. 2019, \bibinfo{title}{The Intrinsic Temperature and Radiative–Convective Boundary Depth in the Atmospheres of Hot Jupiters,} The Astrophysical Journal Letters, 884, L6, \dodoi{10.3847/2041-8213/ab43d0}

\bibitem[{D.~P. Thorngren(2025)Thorngren}]{Thorngren_2025}
Thorngren, D.~P. 2025, The Hot Jupiter Radius Anomaly and Stellar Connections (Springer, Cham), 1–28, \dodoi{10.1007/978-3-319-30648-3_213-1}

\bibitem[{D.~P. {Thorngren} {\&} J.~J. {Fortney}(2018){Thorngren} \& {Fortney}}]{2018AJ....155..214T}
{Thorngren}, D.~P., \& {Fortney}, J.~J. 2018, \bibinfo{title}{{Bayesian Analysis of Hot-Jupiter Radius Anomalies: Evidence for Ohmic Dissipation?},} \aj, 155, 214, \dodoi{10.3847/1538-3881/aaba13}

\bibitem[{D.~P. Thorngren {\&} J.~J. Fortney(2018)Thorngren \& Fortney}]{Thorngren_Fortney_2018}
Thorngren, D.~P., \& Fortney, J.~J. 2018, \bibinfo{title}{Bayesian Analysis of Hot-Jupiter Radius Anomalies: Evidence for Ohmic Dissipation?} The Astronomical Journal, 155, 214, \dodoi{10.3847/1538-3881/aaba13}

\bibitem[{L. {Trafton}(1974){Trafton}}]{1974ApJ...193..477T}
{Trafton}, L. 1974, \bibinfo{title}{{The source of Neptune's internal heat and the value of Neptune's tidal dissipation factor.},} \apj, 193, 477, \dodoi{10.1086/153183}

\bibitem[{P. Tremblin {et~al.}(2017)Tremblin, Chabrier, Mayne, Amundsen, Baraffe, Debras, Drummond, Manners, \& Fromang}]{Tremblin_Chabrier_Mayne_Amundsen_Baraffe_Debras_Drummond_Manners_Fromang_2017}
Tremblin, P., Chabrier, G., Mayne, N.~J., {et~al.} 2017, \bibinfo{title}{Advection of Potential Temperature in the Atmosphere of Irradiated Exoplanets: A Robust Mechanism to Explain Radius Inflation,} The Astrophysical Journal, 841, 30, \dodoi{10.3847/1538-4357/aa6e57}

\bibitem[{J. Tschernitz {\&} P.-A. Bourdin(2025)Tschernitz \& Bourdin}]{Tschernitz_2025}
Tschernitz, J., \& Bourdin, P.-A. 2025, \bibinfo{title}{Granulation and Convectional Driving on Stellar Surfaces,} The Astrophysical Journal Letters, 979, L39, \dodoi{10.3847/2041-8213/adac4f}

\bibitem[{P. Virtanen {et~al.}(2020)Virtanen, Gommers, Oliphant, Haberland, Reddy, Cournapeau, Burovski, Peterson, Weckesser, Bright, {van der Walt}, Brett, Wilson, Millman, Mayorov, Nelson, Jones, Kern, Larson, Carey, Polat, Feng, Moore, {VanderPlas}, Laxalde, Perktold, Cimrman, Henriksen, Quintero, Harris, Archibald, Ribeiro, Pedregosa, {van Mulbregt}, \& {SciPy 1.0 Contributors}}]{2020SciPy-NMeth}
Virtanen, P., Gommers, R., Oliphant, T.~E., {et~al.} 2020, \bibinfo{title}{{{SciPy} 1.0: Fundamental Algorithms for Scientific Computing in Python},} Nature Methods, 17, 261, \dodoi{10.1038/s41592-019-0686-2}

\bibitem[{L. Wang {\&} F. Dai(2019)Wang \& Dai}]{Wang_Dai_2019}
Wang, L., \& Dai, F. 2019, \bibinfo{title}{Dusty Outflows in Planetary Atmospheres: Understanding “Super-puffs” and Transmission Spectra of Sub-Neptunes,} The Astrophysical Journal Letters, 873, L1, \dodoi{10.3847/2041-8213/ab0653}

\bibitem[{{}{Wang Bo} {et~al.}(2025){Wang Bo}, {Xi}, {Jianguo}, {Jiawen}, {Xiaowen}, \& {Wutong}}]{2025SoSyR..59....6W}
{Wang Bo}, {Xi}, L., {Jianguo}, Y., {et~al.} 2025, \bibinfo{title}{{A Plausible Minimum Value of the Neptunian Tidal Dissipation Factor Estimated from Triton's Astrometric Observations},} Solar System Research, 59, 6, \dodoi{10.1134/S0038094624601440}

\bibitem[{L. Welbanks {et~al.}(2024{\natexlab{a}})Welbanks, Bell, Beatty, Line, Ohno, Fortney, Schlawin, Greene, Rauscher, McGill, Murphy, Parmentier, Tang, Edelman, Mukherjee, Wiser, Lagage, Dyrek, \& Arnold}]{Welbanks_Bell_Beatty_Line_Ohno_Fortney_Schlawin_Greene_Rauscher_McGill_etal._2024}
Welbanks, L., Bell, T.~J., Beatty, T.~G., {et~al.} 2024{\natexlab{a}}, \bibinfo{title}{A High Internal Heat Flux and Large Core in a Warm Neptune Exoplanet,} Nature, 630, 836–840, \dodoi{10.1038/s41586-024-07514-w}

\bibitem[{L. Welbanks {et~al.}(2024{\natexlab{b}})Welbanks, Bell, Beatty, Line, Ohno, Fortney, Schlawin, Greene, Rauscher, McGill, Murphy, Parmentier, Tang, Edelman, Mukherjee, Wiser, Lagage, Dyrek, \& Arnold}]{https://doi.org/10.5281/zenodo.10780448}
Welbanks, L., Bell, T.~J., Beatty, T.~G., {et~al.} 2024{\natexlab{b}}, Products and Data for "A High Internal Heat Flux and Large Core for the Inflated Warm Neptune WASP-107b", Zenodo, \dodoi{10.5281/ZENODO.10780448}

\bibitem[{Y. Wu {et~al.}(2026{\natexlab{a}})Wu, Zhang, Ma, Chen, Wang, Liu, Yu, Chen, \& Ma}]{Wu_Zhang_Ma_Chen_Wang_Liu_Yu_Chen_Ma_2026}
Wu, Y., Zhang, Z., Ma, X., {et~al.} 2026{\natexlab{a}}, \bibinfo{title}{Evidence for a Nonzero Eccentricity Superpuff Exoplanet WASP-107 b Using JWST Occultation Observation,} The Astrophysical Journal Letters, 996, L28, \dodoi{10.3847/2041-8213/ae2ac8}

\bibitem[{S.~W. Yee {\&} S. Vissapragada(2026)Yee \& Vissapragada}]{Yee_Vissapragada_2026}
Yee, S.~W., \& Vissapragada, S. 2026, \bibinfo{title}{“Popcorn Planets” Are Not Actively Inflated by Eccentricity Tides,} The Astrophysical Journal Letters, 1000, L54, \dodoi{10.3847/2041-8213/ae517e}

\bibitem[{S. {Yoshida} {et~al.}(2023){Yoshida}, {Vissapragada}, {Latham}, {Bieryla}, {Thorngren}, {Eastman}, {L{\'o}pez-Morales}, {Barkaoui}, {Beichman}, {Berlind}, {Buchave}, {Calkins}, {Ciardi}, {Collins}, {Cosentino}, {Crossfield}, {Dai}, {DiTomasso}, {Dowling}, {Esquerdo}, {For{\'e}s-Toribio}, {Ghedina}, {Goliguzova}, {Golub}, {Gonzales}, {Horta}, {Higuera}, {Hoch}, {Horne}, {Howell}, {Jenkins}, {Klusmeyer}, {Laloum}, {Lissauer}, {Logsdon}, {Malavolta}, {Matson}, {Matthews}, {McLeod}, {Medina}, {Mu{\~n}oz}, {Osborn}, {Safonov}, {Schlieder}, {Schmidt}, {Schweiker}, {Seager}, {Sozzetti}, {Srdoc}, {Stef{\'a}nsson}, {Strakhov}, {Striegel}, {Villase{\~n}or}, \& {Winn}}]{2023AJ....166..181Y}
{Yoshida}, S., {Vissapragada}, S., {Latham}, D.~W., {et~al.} 2023, \bibinfo{title}{{TESS Spots a Super-puff: The Remarkably Low Density of TOI-1420b},} \aj, 166, 181, \dodoi{10.3847/1538-3881/acf858}

\bibitem[{A.~N. Youdin {\&} J.~L. Mitchell(2010)Youdin \& Mitchell}]{Youdin_Mitchell_2010}
Youdin, A.~N., \& Mitchell, J.~L. 2010, \bibinfo{title}{THE MECHANICAL GREENHOUSE: BURIAL OF HEAT BY TURBULENCE IN HOT JUPITER ATMOSPHERES,} The Astrophysical Journal, 721, 1113, \dodoi{10.1088/0004-637X/721/2/1113}

\bibitem[{H. Yu {\&} F. Dai(2024)Yu \& Dai}]{Yu_Dai_2024}
Yu, H., \& Dai, F. 2024, \bibinfo{title}{Are WASP-107-like Systems Consistent with High-eccentricity Migration?} The Astrophysical Journal, 972, 159, \dodoi{10.3847/1538-4357/ad5ffb}

\bibitem[{X. Yu {et~al.}(2026)Yu, Glein, Thorngren, \& Murray}]{Yu_Glein_Thorngren_Murray_2026}
Yu, X., Glein, C.~R., Thorngren, D.~P., \& Murray, D.~F. 2026, \bibinfo{title}{Unusually Hot Interiors Could Reconcile the Missing-methane Problem for Warm-to-hot Exoplanets with Hydrogen Atmospheres,} The Astrophysical Journal, 1003, 194, \dodoi{10.3847/1538-4357/ae5b6b}

\bibitem[{B. Zuckerman(2019)Zuckerman}]{Zuckerman_2019}
Zuckerman, B. 2019, \bibinfo{title}{The Nearby, Young, Argus Association: Membership, Age, and Dusty Debris Disks,} The Astrophysical Journal, 870, 27, \dodoi{10.3847/1538-4357/aaee66}

\end{thebibliography}
\end{document}